\documentclass[fleqn]{2023SCGE}
\usepackage[utf8]{inputenc}

\usepackage{orcidlink}
\usepackage{float}
\usepackage{placeins}
\usepackage[percent]{overpic} 
\usepackage{array}
\newcolumntype{L}[1]{>{\raggedright\arraybackslash}p{#1}}
\begin{document}

\ensubject{subject}

\ArticleType{Invited Review}
\Year{2026}
\Vol{69}
\No{12}
\ReceiveDate{June 17, 2026}
\AcceptDate{August 28, 2026}
\OnlineDate{November 2, 2026}

\title{Diagnosing dark energy in the post-DESI era: From effective dynamics to multi-probe consistency tests} {Diagnosing dark energy in the post-DESI era: From effective dynamics to multi-probe consistency tests}

\author[1,2,3]{Xin Zhang}{zhangxin@neu.edu.cn}
\AuthorMark{Xin Zhang}

\AuthorCitation{Xin Zhang}

\address[1]{Liaoning Key Laboratory of Cosmology and Astrophysics, College of Sciences, Northeastern University, Shenyang 110819, China}
\address[2]{MOE Key Laboratory of Data Analytics and Optimization for Smart Industry, Northeastern University, Shenyang 110819, China}
\address[3]{National Frontiers Science Center for Industrial Intelligence and Systems Optimization, Northeastern University, Shenyang 110819, China}

\abstract{The recent baryon acoustic oscillation (BAO) measurements from the Dark Energy Spectroscopic Instrument (DESI) have sharpened one of the central questions in modern cosmology: whether cosmic acceleration is driven by a true cosmological constant or by new physics in the dark sector, gravity, or the early Universe. Although DESI BAO data alone remain broadly consistent with flat $\Lambda$CDM model, their combination with cosmic microwave background (CMB) and supernova observations shows a moderate preference for an evolving dark-energy equation of state, often associated with effective phantom-crossing behavior. This preference should not be interpreted as a definitive detection of a time-varying dark-energy fluid. Rather, it exposes a broader degeneracy among late-time dynamical dark energy, dark-sector interactions, modified gravity, early-Universe sound-horizon calibration, neutrino-mass inference and residual systematics. In this review, we summarize the post-DESI status of dark-energy research, emphasizing both the significance and the limitations of the present evidence. We discuss dynamical dark energy as an effective description of the expansion history, compare it with interacting dark-energy and modified-gravity interpretations, and examine how the Hubble tension, the $S_8$ tension and cosmological neutrino-mass constraints act as joint consistency tests of the underlying framework. We further highlight the role of future geometry, growth, absolute-distance and baryon-distribution probes, together with reproducible multi-probe likelihoods, in distinguishing physical mechanisms from statistical fluctuations and residual systematics. We argue that the post-DESI era is shifting dark-energy research from parameter fitting toward multi-sector physical diagnosis.}



\maketitle


\makeatletter
\begingroup
\renewcommand{\thefootnote}{}
\long\def\@makefntext#1{\noindent #1}
\ifx\@onlyoneemail\@empty
  \footnotetext{*Corresponding author (email:~\@authoremail)}
\else
  \footnotetext{*Corresponding authors (\@authoremail)}
\fi
\endgroup
\makeatother



\begin{multicols}{2}

\section{Introduction}
\label{sec:introduction}

The discovery of cosmic acceleration established dark energy as one of
the central problems in modern cosmology and fundamental physics
\cite{SupernovaSearchTeam:1998fmf,SupernovaCosmologyProject:1998vns}.  In its minimal form, the flat
$\Lambda$ cold dark matter ($\Lambda$CDM) model provides a remarkably
successful phenomenological description of the Universe.  With only a
small number of parameters, it connects the anisotropies of the cosmic
microwave background (CMB), the baryon acoustic oscillation (BAO)
standard ruler, the abundance and clustering of galaxies, type Ia
supernova luminosity distances, primordial light-element abundances,
and the growth of large-scale structure into a single coherent
cosmological framework \cite{Planck:2018vyg,eBOSS:2020yzd}.  The success of
this model is not merely numerical.  It provides a simple and predictive
history of the Universe, from an almost homogeneous primordial plasma
to the cosmic web observed today.

Yet this success also exposes a profound incompleteness.  In
$\Lambda$CDM, about 95 percent of the cosmic energy budget is assigned
to two components whose microscopic nature remains unknown.  Cold dark
matter is gravitationally indispensable but has not yet been identified
as a particle or field in laboratory experiments.  Dark energy is
represented by a cosmological constant, mathematically equivalent to a
constant vacuum-energy density, but the observed value is enormously
smaller than naive quantum-field-theory expectations.  Moreover, the
cosmological constant gives no physical explanation for why dark energy
becomes dynamically important only in the recent Universe.  In this
sense, $\Lambda$CDM is an extraordinarily successful effective model,
but it is not yet a physical theory of the dark sector
\cite{Weinberg1989,Carroll:2000fy,Peebles:2002gy,Copeland:2006wr}.

The increasing precision of cosmological observations has made this
incompleteness more urgent.  Several tensions have emerged between
parameters inferred from different epochs or different physical probes.
The most widely discussed is the Hubble tension: the value of the
Hubble constant $H_0$ inferred from the CMB within $\Lambda$CDM is
significantly lower than that obtained from local distance-ladder
measurements based on Cepheids and type Ia supernovae
\cite{Riess:2021jrx,DiValentino:2021izs,Verde:2019ivm,Vagnozzi:2023nrq,Kamionkowski:2022pkx}.  A second tension
concerns the amplitude of matter clustering, often expressed through
$S_8\equiv \sigma_8(\Omega_m/0.3)^{1/2}$, for which some weak-lensing
surveys prefer lower values than those inferred from the CMB
\cite{Heymans:2020gsg,DES:2021wwk,DiValentino:2020vvd,Wright:2025xka,Pantos:2026koc}.  These discrepancies
may still arise from residual systematics, statistical fluctuations,
or limitations in theoretical modeling.  However, their persistence has
changed the nature of precision cosmology.  The field is no longer only
measuring parameters within a fixed model; it is testing the internal
consistency of the model itself.

Recent BAO measurements from the Dark Energy Spectroscopic Instrument
(DESI) have sharpened this situation.  DESI has mapped the three-dimensional
large-scale structure of the Universe with unprecedented statistical
power, using millions of galaxies and quasars to trace the BAO feature
over a wide redshift range \cite{DESI:2024mwx,DESI:2025zgx}.
The central message of the DESI results is subtle but potentially
far-reaching.  DESI BAO measurements alone remain broadly consistent
with flat $\Lambda$CDM.  However, when combined with CMB and type Ia
supernova data, they show a preference for an evolving dark-energy
equation of state over a strict cosmological constant
\cite{DESI:2025zgx,DESI:2025fii}.  In the widely used
Chevallier--Polarski--Linder (CPL) parameterization \cite{Chevallier:2000qy,Linder:2002et}, $w(a)=w_0+w_a(1-a)$,
the preferred region is often characterized by $w_0>-1$ and $w_a<0$.
This direction is naturally associated with an effective
phantom-to-quintessence trend, although whether the phantom divide is
actually crossed over the observed redshift range depends on the
detailed values of $w_0$ and $w_a$.  The statistical significance depends on
the data combination, in particular on the supernova sample and CMB
likelihood adopted, and it has not reached the discovery threshold
usually required in fundamental physics.  Nevertheless, DESI has
provided one of the strongest current hints that the late-time
expansion history may deviate from that predicted by a cosmological
constant.

This possible phantom-crossing behavior is theoretically nontrivial.
A single minimally coupled canonical scalar field cannot cross
$w=-1$ without encountering a pathology in the standard effective-fluid
description.  Phantom fields can realize $w<-1$ at the background level \cite{Caldwell:1999ew},
but they often suffer from ghost instabilities.  More general models,
including quintom scenarios, noncanonical scalar fields, effective
field theories of dark energy, interacting dark-sector models, and
modified gravity, can reproduce an effective crossing, but each
introduces additional theoretical assumptions and observational
constraints \cite{Feng:2004ad,Copeland:2006wr,DeFelice:2010aj,
Clifton:2011jh,Cai:2025mas}.  Therefore, the post-DESI question is not simply whether
the best-fit value of $w$ differs from $-1$.  The more fundamental
question is what physical sector is responsible if the reconstructed
late-time expansion history differs from $\Lambda$CDM.

This distinction is crucial because the same background expansion can
often be generated by different physical mechanisms.  A time-dependent
equation of state $w(z)$ is the most direct phenomenological
description of a non-$\Lambda$ expansion history, but it need not be
the true equation of state of a fundamental dark-energy component.  If
dark matter and dark energy exchange energy or momentum, the cold-dark-matter density will not dilute exactly as $a^{-3}$, and an observer who
assumes the standard dilution law may infer an effective $w(z)$ that
crosses the phantom divide \cite{Amendola:1999er,Zhang:2005rg,Valiviita:2008iv,Zhang:2017ize,Li:2014eha,Li:2023fdk}.  Likewise, in modified gravity
or nonminimally coupled scalar-tensor theories, changes in the relation
between matter, geometry, and expansion may appear as an effective
dark-energy dynamics \cite{Clifton:2011jh,Bellini:2014fua,
Gleyzes:2013ooa,Wang:2025znm}.  In this sense, DESI has turned dark energy from a
parameter-estimation problem into a physical-diagnosis problem.

The diagnostic character of the problem becomes even clearer when
cosmic tensions are considered together.  A late-time dynamical
dark-energy model that improves the fit to DESI BAO, CMB, and supernova
data does not automatically solve the Hubble tension.  Indeed, the
phantom-crossing direction preferred by some DESI combinations may
further complicate the comparison with local high-$H_0$ measurements,
because changing the late-time equation of state does not by itself
reduce the early-Universe sound horizon.  Conversely, early-Universe
solutions to the Hubble tension, such as early dark energy or additional
relativistic species, must still reproduce the DESI BAO distances, CMB
lensing, the matter power spectrum, and low-redshift structure-growth
measurements \cite{Knox:2019rjx,Schoneberg:2021qvd,Poulin:2018cxd,Bella:2026zuk}.
Similarly, neutrino-mass constraints and the $S_8$ tension are entangled
with assumptions about the dark-energy sector.  A model that appears to
resolve one tension may worsen another.

The next stage of dark-energy research must therefore move beyond
isolated probes and isolated anomalies.  Future progress will require
orthogonal measurements of geometry, growth, and absolute distance.
Large optical and near-infrared surveys, including DESI, Euclid, the
Vera C. Rubin Observatory, the Nancy Grace Roman Space Telescope, the
China Space-station Survey Telescope (CSST), and wide-field spectroscopic
facilities, will refine BAO, weak-lensing, redshift-space-distortion,
cluster, and supernova constraints \cite{EUCLID:2011zbd,LSSTScience:2009jmu,
Spergel:2015sza,Gong:2019yxt}.  Gravitational-wave standard sirens from
ground- and space-based detectors will provide an independent route to
absolute distances and the Hubble constant \cite{Schutz1986,
LIGOScientific:2017adf,Zhang:2019ylr,Jin:2025dvf}.  Fast radio bursts
(FRBs) and 21 cm intensity mapping will open complementary radio
windows on the baryon distribution and large-scale structure
\cite{Zhou:2014yta, Gao:2014iva,Macquart:2020lln,Zhao:2020ole,Zhang:2023gye,Connor:2024mjg,Zhang:2025yhi,Xu:2020uws,Bull:2014rha,Wu:2021vfz}.
CMB lensing and next-generation CMB experiments will continue to anchor
early-Universe physics, neutrino-mass inference, and the growth of
structure \cite{SimonsObservatory:2018koc,CMB-S4:2016ple}.  The key
advance will not be precision alone, but the ability of these probes to
break degeneracies among dynamical dark energy, interacting dark
sectors, modified gravity, and residual systematics.

In this review, we summarize the current status and future prospects of
dark-energy research in the post-DESI era. A recent complementary review has summarized the DESI-era
evidence for dynamical dark energy, possible beyond-$\Lambda$CDM
interpretations, and their connections with the $H_0$, $S_8$, and
neutrino-mass tensions~\cite{Li:2026asg}. Here we adopt a different,
diagnostic perspective, emphasizing how multi-probe consistency
across geometry, growth, absolute distances, particle-sector
inference, and emerging observables can distinguish among competing
physical explanations and residual systematics. We first discuss what DESI
has changed, emphasizing both the strength and the limitations of the
current evidence for dynamical dark energy. We then examine dynamical
dark energy as an effective description of the expansion history, with
particular attention to the physical meaning of phantom crossing. We
next compare this description with interacting dark-energy models and
modified-gravity scenarios, focusing on how perturbations and
structure-growth observables can break the background degeneracy. We
then reinterpret the Hubble tension, the $S_8$ tension, and neutrino
mass as joint consistency tests of the cosmological framework. Finally,
we discuss how future optical, radio, CMB, and gravitational-wave
observations, together with reproducible multi-probe data-analysis
platforms, may determine whether the present hints represent new
physics in the dark sector or a stress test that ultimately strengthens
$\Lambda$CDM.



\section{What DESI has changed}
\label{sec:desi_changed}

BAO provides one of the cleanest geometrical
probes of cosmic expansion.  Acoustic waves in the tightly coupled
photon--baryon plasma before recombination imprint a characteristic
comoving scale in the late-time distribution of matter.  This scale,
calibrated by early-Universe physics, acts as a standard ruler.  Its
transverse and radial projections constrain, respectively, the angular
diameter distance $D_A(z)$ and the Hubble expansion rate $H(z)$,
usually through combinations such as $D_M(z)/r_d$, $D_H(z)/r_d$ and
$D_V(z)/r_d$, where $r_d$ is the sound horizon at the baryon drag epoch.
Because BAO measurements depend primarily on large-scale geometry and
are relatively robust against nonlinear structure formation, galaxy
bias and astrophysical calibration uncertainties, they occupy a
privileged position in the dark-energy program
\cite{SDSS:2005xqv,2dFGRS:2005yhx,Seo:2007ns,eBOSS:2020yzd}.

DESI has substantially
advanced this program.  By measuring redshifts for millions of galaxies
and quasars, DESI constructs a three-dimensional map of the large-scale
structure over a wide redshift range.  The DESI Data Release 2 (DR2)
BAO analysis uses more than 14 million galaxies and quasars from three
years of operation, together with Lyman-$\alpha$ forest BAO information
from companion analyses, to obtain the most precise BAO distance
measurements to date over much of the late-time cosmic history
\cite{DESI:2025zgx,DESI:2025zpo}.  In this sense, DESI is not
merely an incremental improvement over previous galaxy surveys.  It
provides a high-precision map of the expansion history at the epoch
where dark energy becomes dynamically important.

The main cosmological implication of DESI is subtle.  DESI BAO data
alone do not rule out flat $\Lambda$CDM.  Indeed, the BAO
distance--redshift relation measured by DESI DR2 is broadly consistent
with previous BAO measurements and can be well described within the
standard model \cite{DESI:2025zgx}.  This point is essential:
DESI has not produced a single-probe discovery of dynamical dark
energy.  Instead, its importance lies in the way its precise BAO
measurements interact with other cosmological data sets.  When DESI
BAO is combined with CMB information, the parameters preferred by BAO
and those inferred from the CMB under $\Lambda$CDM show a mild but
non-negligible tension.  This tension can be alleviated by allowing the
dark-energy equation of state to evolve with time
\cite{DESI:2025zgx,DESI:2025fii}.

The standard phenomenological description used for this purpose is the
Chevallier--Polarski--Linder parameterization,
\begin{equation}
    w(a)=w_0+w_a(1-a),
    \label{eq:CPL_sec2}
\end{equation}
where $w=-1$ corresponds to a cosmological constant.  In the DESI DR2
analysis, the combination of DESI BAO and CMB data favors a region of
the $w_0$--$w_a$ plane characterized by
\begin{equation}
    w_0>-1,\quad w_a<0 .
\end{equation}
This quadrant corresponds to an effective equation of state that can
be more negative than $-1$ at earlier times while evolving toward a
less negative value today. It is often described as a phantom-crossing or phantom-to-quintessence (or quintom-B type \cite{Feng:2004ad,Li:2025vuh}) behavior.  Quantitatively,
the preference for the $w_0w_a$CDM model over $\Lambda$CDM is about
$3.1\sigma$ for the DESI BAO+CMB combination, and ranges from roughly
$2.8\sigma$ to $4.2\sigma$ when different type Ia supernova samples are
included \cite{DESI:2025zgx,DESI:2025fii,DES:2024jxu,Brout:2022vxf,
Rubin:2023jdq,DES:2025sig}.  The precise significance depends on the choice of
supernova compilation, CMB likelihood, external priors and model
comparison statistic.

\begin{figure}[H]
\centering
\includegraphics[width=0.48\textwidth]{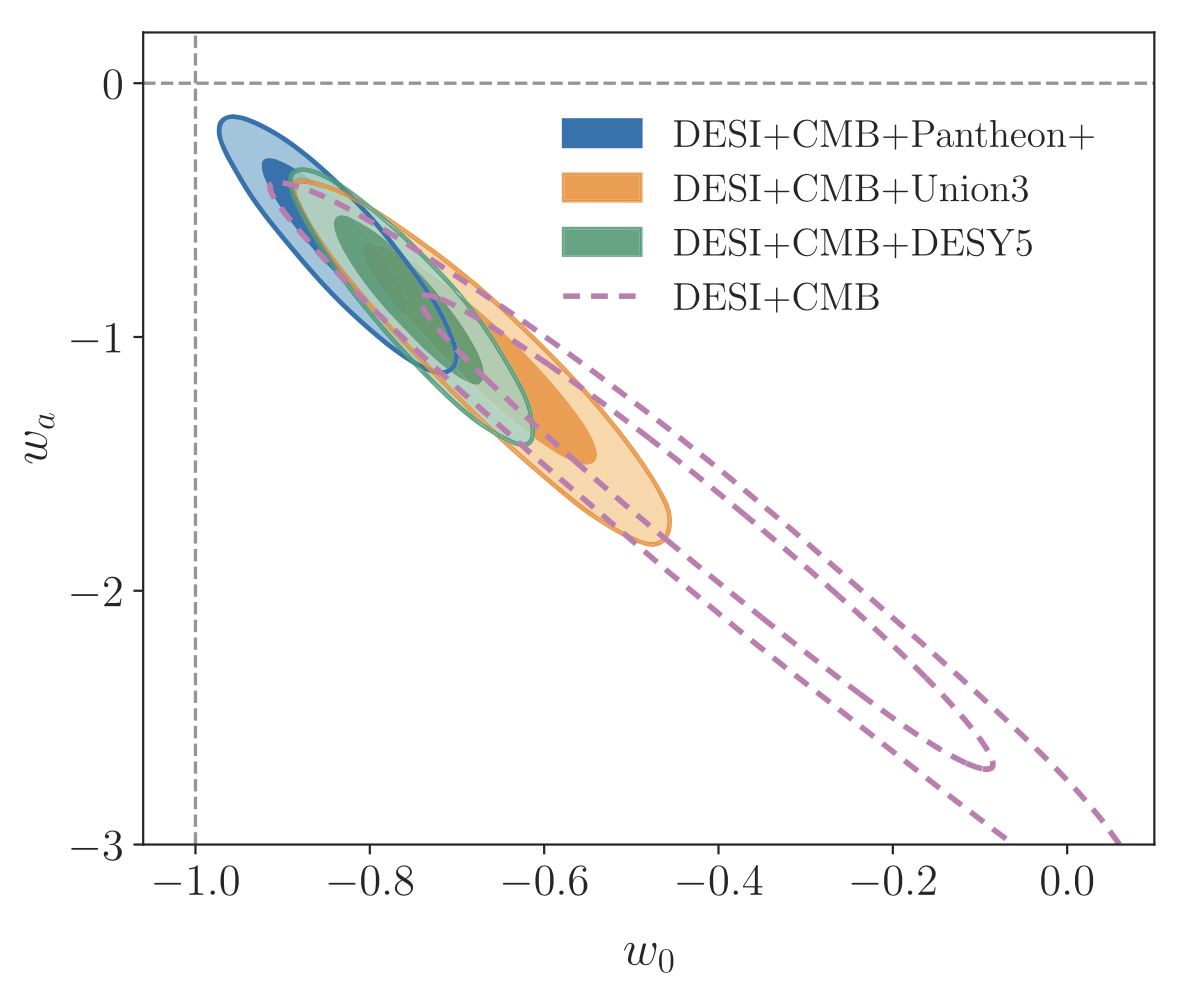}
\caption{
Constraints in the $w_0$--$w_a$ plane for the CPL parameterization
from DESI BAO combined with CMB and different type Ia supernova
samples.  The gray dashed lines mark the $\Lambda$CDM limit,
$(w_0,w_a)=(-1,0)$.  The joint data combinations prefer a region with
$w_0>-1$ and $w_a<0$, corresponding to an effective
phantom-to-quintessence trend in the late-time expansion history.
This preference should be interpreted as evidence for an effective
deviation from a cosmological constant, rather than as a direct
identification of the underlying dark-energy physics.  Reproduced from
Fig.~11 of ref.~\cite{DESI:2025zgx} with permission.
}
\label{fig:w0wa_desi}
\end{figure}

The direction of the current preference can be visualized in the
$w_0$--$w_a$ plane.  Figure~\ref{fig:w0wa_desi} shows the constraints
obtained by combining DESI BAO with CMB data and with three different
type Ia supernova compilations.  Although the precise contours depend
on the supernova sample, the preferred regions consistently move away
from the $\Lambda$CDM point toward the quadrant with $w_0>-1$ and
$w_a<0$.

This figure illustrates both the strength and the limitation of the
post-DESI evidence.  On one hand, the displacement of the joint
constraints from the $\Lambda$CDM point is not random in the
$w_0$--$w_a$ plane; it selects a coherent direction that can be
described as an effective phantom-to-quintessence trend.  On the other
hand, the figure is a diagnostic plot, not a direct measurement of a
microscopic dark-energy equation of state.  The same region in the
$w_0$--$w_a$ plane may arise from a genuine dynamical dark-energy
component, an interaction in the dark sector, a modification of gravity,
a change in early-Universe calibration, or residual data-set
systematics.  This is why the DESI result should be treated as the
starting point of a physical diagnosis rather than as the endpoint of
dark-energy model selection.

This pattern changes the status of dynamical dark energy.  Before
DESI, evolving dark energy was a natural and widely studied extension
of $\Lambda$CDM, but the cosmological-constant model remained strongly
preferred by the combination of simplicity and data.  After DESI DR2,
dynamical dark energy has become a leading diagnostic hypothesis for
the late-time expansion history.  It is no longer merely a broad
theoretical possibility; it is a concrete phenomenological direction
selected by the combination of high-precision BAO, CMB and supernova
data.  However, the same facts also define the limitations of the
evidence.  The preference is not driven by DESI BAO alone, it is
sensitive to data combinations, and it has not reached the conventional
discovery threshold.  A careful formulation is therefore necessary:
DESI has provided strong indications that $\Lambda$CDM is under stress in
joint late- and early-Universe data, but it has not established
dynamical dark energy as a definitive new component.

The reason DESI is so constraining can be understood from the role of
the sound horizon.  BAO observations measure distances in units of
$r_d$.  The CMB constrains both the angular acoustic scale and the
physical densities that determine $r_d$ under standard early-Universe
physics.  Combining CMB and BAO therefore links early-Universe
calibration to late-time distances.  In flat $\Lambda$CDM, this link is
highly predictive: once the physical matter and baryon densities are
fixed, the late-time distance--redshift relation has little freedom.
A small mismatch between the DESI BAO distances and the CMB-calibrated
$\Lambda$CDM prediction can therefore translate into a significant
preference for additional late-time freedom.  The CPL model provides
one such freedom by changing $H(z)$ at redshifts where BAO and
supernovae are most sensitive.

At the same time, this also explains why the DESI result should not be
identified directly with a measurement of the microscopic nature of
dark energy.  BAO primarily constrains the background geometry.  It
does not by itself determine whether a deviation in $H(z)$ arises from
a true time-dependent dark-energy equation of state, an interaction
between dark matter and dark energy, a modification of gravity, a
change in the early sound horizon, spatial curvature, neutrino-sector
physics, or residual systematics in one or more data sets.  In other
words, $w_0$ and $w_a$ should be viewed first as effective diagnostic
parameters.  If their best-fit values differ from $(-1,0)$, the next
question is not only how large the deviation is, but which physical
interpretation can reproduce it while remaining consistent with
structure growth, lensing, CMB anisotropies, local gravity constraints
and astrophysical systematics.

The DESI-preferred quadrant is especially informative because it is
not the generic expectation of the simplest dark-energy models.  A
canonical minimally coupled scalar field with a standard kinetic term
can realize quintessence-like behavior with $w>-1$, but it cannot
smoothly cross the phantom divide $w=-1$.  A purely phantom field can
produce $w<-1$ at the background level, but typically introduces ghost
instabilities.  Quintom models, noncanonical scalar fields, effective
field theories of dark energy, interacting dark sectors and modified
gravity can realize effective crossing behavior, but they introduce
additional degrees of freedom and stability conditions
\cite{Caldwell:1999ew,Feng:2004ad,Copeland:2006wr,DeFelice:2010aj,
Clifton:2011jh,Cai:2025mas}.  Thus the empirical preference for
$w_0>-1,w_a<0$ is not merely a statement about two parameters.  It
points to a theoretical fork: either the apparent crossing is an
effective description of more complicated physics, or the current data
combination is being influenced by hidden systematics or statistical
fluctuations.

A second important consequence is that the DESI hint does not
automatically solve the Hubble tension.  The Hubble tension is often
phrased as a discrepancy between the CMB-inferred value of $H_0$ under
$\Lambda$CDM and local distance-ladder measurements
\cite{Riess:2021jrx,DiValentino:2021izs,Verde:2019ivm,Vagnozzi:2023nrq,Kamionkowski:2022pkx}.  The most direct way to
raise the CMB-inferred $H_0$ is usually to reduce the early-Universe
sound horizon, for example through early dark energy, additional
relativistic species or other pre-recombination physics
\cite{Poulin:2018cxd,Knox:2019rjx,Schoneberg:2021qvd,Bella:2026zuk}.  A late-time
CPL-like modification changes the distance--redshift relation after
recombination, but it does not by itself reduce $r_d$.  Moreover, the
DESI-preferred phantom-crossing direction is not generally aligned
with the local high-$H_0$ solution.  Therefore, DESI has made the
Hubble problem more structured rather than simply solved.  The late-
time expansion history may be under stress, but the stress does not
point uniquely toward the local-distance-ladder value of $H_0$.

A third consequence concerns neutrino mass and structure growth.
Massive neutrinos suppress small-scale clustering and are correlated
with $\Omega_m$, $H_0$, $S_8$ and dark-energy parameters.  Because
DESI changes the geometric constraints on the late-time expansion, it
also changes the parameter degeneracies that determine cosmological
limits on $\sum m_\nu$.  In $\Lambda$CDM-like analyses, some data
combinations can even prefer formally negative effective neutrino
masses, a sign that the model is being used to absorb inconsistencies
among data sets rather than describing a physical neutrino sector
\cite{Elbers:2025vlz}.  Allowing dynamical dark energy, adding weak
lensing or changing the dark-sector model can shift the inferred
neutrino-mass constraints \cite{Zhang:2015uhk,Zhang:2017rbg,Guo:2017hea,Feng:2017nss,Guo:2018gyo,Feng:2019jqa,Feng:2026pzs,Du:2024pai}.  Thus DESI has strengthened the connection
between dark-energy physics and particle-sector inference.


{
The role of supernovae is also central.  BAO provides absolute
distance information only after calibration by $r_d$, while type Ia
supernovae provide high-precision relative luminosity distances over
the low- and intermediate-redshift Universe.  The combination of BAO
and supernovae is therefore particularly sensitive to the shape of
$H(z)$ at late times.  In the $(\Omega_m,H_0r_d)$ plane, the DESI BAO
and CMB constraints are mildly displaced, with DESI favoring a
somewhat lower $\Omega_m$ and a higher $H_0r_d$ than the
CMB-calibrated $\Lambda$CDM prediction \cite{DESI:2025zgx}, while
the supernova compilations generally prefer higher $\Omega_m$ values,
with the detailed preference depending on the sample
\cite{DESI:2025zgx}.  Allowing the additional $(w_0,w_a)$ freedom
changes the redshift dependence of the late-time expansion history
and can therefore accommodate these different distance--redshift
preferences more flexibly than $\Lambda$CDM.  Different supernova
compilations---including PantheonPlus, Union3 and DESY5---then lead to
different levels of preference for dynamical dark energy when
combined with DESI and CMB data
\cite{Brout:2022vxf,Rubin:2023jdq,DES:2024jxu,DESI:2025zgx}.  This
dependence does not invalidate the DESI result, but it emphasizes
that supernova calibration, selection effects, host-galaxy
correlations, dust treatment and sample consistency remain crucial
for interpreting the evidence.  In the post-DESI era, supernovae are
not merely supporting data; they are part of the diagnostic machinery
that determines whether the apparent deviation from $\Lambda$CDM is
robust.
}

It is therefore useful to distinguish four statements of increasing
strength.  The first is that DESI has measured BAO distances with
unprecedented precision.  This is secure.  The second is that DESI BAO
combined with CMB and supernova data prefers more freedom in the
late-time expansion history than flat $\Lambda$CDM allows.  This is a
strong current result, but it is data-combination dependent.  The third
is that the preferred freedom is well described by a CPL-like model in
the region $w_0>-1,w_a<0$.  This is a useful phenomenological summary,
but not a unique physical interpretation.  The fourth is that dark
energy is definitively dynamical.  This conclusion is not yet
established.

This hierarchy of claims is important for the field.  Overstating the
DESI result risks turning an important consistency test into a premature
discovery claim.  Understating it risks missing one of the most
significant current challenges to the cosmological constant.  The
balanced interpretation is that DESI has made $\Lambda$CDM
observationally vulnerable in a precise and testable way.  It has
identified a region of phenomenological parameter space that improves
the joint fit to major data sets.  It has also exposed the need to
separate effective descriptions from physical mechanisms.

At the same time, there remains substantial caution in the cosmology community about interpreting the current
DESI-era preference as evidence for definitive new late-time
physics. Several recent analyses have emphasized that the
apparent preference for dynamical dark energy remains
sensitive to data selection and supernova calibration~\cite{DESI:2024mwx,DESI:2025zgx,DES:2024jxu,Brout:2022vxf,
Rubin:2023jdq}, as well as to reconstruction
methodology and prior assumptions~\cite{Trotta:2008qt,Ong:2025utx,Sakr:2025daj,Linder:2005ne,Huterer:2002hy,Holsclaw:2010nb,
Shafieloo:2012rs,Gerardi:2019obr}. In particular, different
supernova compilations, likelihood implementations and
parameterizations of $w(z)$ can lead to noticeable shifts in the
inferred significance of phantom-crossing behavior and in the
preferred region of the $(w_0,w_a)$ plane.

From a statistical perspective, improvements in best-fit
$\chi^2$ do not automatically imply strong evidence for additional
physical degrees of freedom. Flexible parametrizations such as
CPL enlarge the accessible parameter volume and may partially
absorb mild inconsistencies among data sets. Bayesian evidence
comparisons therefore often indicate that the current preference
for dynamical extensions over $\Lambda$CDM remains limited
once model complexity and prior volume effects are taken into
account~\cite{Trotta:2008qt,Ong:2025utx}. Related discussions have also pointed out that
parameterization and reconstruction freedom may amplify
the apparent significance of evolving dark-energy behavior in
specific parametrizations~\cite{Sakr:2025daj,Linder:2005ne}.

There also remains no universally compelling theoretical target
selected by current observations. Canonical quintessence,
phantom-like models, interacting dark sectors and modified
gravity can all reproduce qualitatively similar background
expansion histories over the redshift range currently probed by
DESI~\cite{Copeland:2006wr,Joyce:2014kja,Wang:2016lxa,Clifton:2011jh}, while residual observational systematics --- especially in
supernova calibration and low-redshift distance measurements
--- cannot yet be fully excluded~\cite{Scolnic:2021amr,Brout:2022vxf}. From this perspective, the
present observational situation may reflect an emerging global
consistency problem in precision cosmology rather than a
definitive detection of a time-evolving dark-energy component~\cite{Abdalla:2022yfr}.

A conservative interpretation is therefore that current DESI-era
data provide a persistent phenomenological indication that the
standard $\Lambda$CDM framework is under increasing stress,
but not yet a compelling identification of the underlying
physical origin of that stress. In this sense, the most important
legacy of DESI may ultimately be that it has transformed dark
energy from a parameter-fitting exercise into a broader program
of consistency tests across multiple cosmological sectors.

The next step is therefore not simply to refine the value of
$(w_0,w_a)$.  It is to determine whether the DESI-driven preference is
seen consistently across independent geometrical probes, whether it is
accompanied by corresponding signatures in structure growth, and
whether it can be embedded in a stable physical theory.  If future DESI
data, Euclid, Rubin, Roman, CSST, independent supernova samples, CMB
lensing, redshift-space distortions and weak-lensing surveys all point
toward the same departure from $\Lambda$CDM, the case for new late-time
physics will become compelling.  If the preference weakens or becomes
inconsistent among probes, the present signal may instead reveal the
limits of current data combinations and systematic modeling.  Either
outcome will be scientifically decisive.  DESI has changed dark-energy
research by turning the cosmological constant from a passive baseline
into an active hypothesis under precision scrutiny.

This broader perspective naturally motivates the investigation of possible physical origins of an effective evolving equation of state, including scalar-field dynamics, interacting dark sectors, and modifications of gravity. We now turn to these possibilities.


\section{Dynamical dark energy: effective description or physical reality?}
\label{sec:dynamical_dark_energy}

The most direct response to a possible deviation from $\Lambda$CDM is
to relax the assumption that the dark-energy equation of state is
exactly constant and equal to $-1$.  In this approach, dark energy is
described by an effective pressure-to-density ratio,
\begin{equation}
    w(z)\equiv \frac{p_{\rm de}(z)}{\rho_{\rm de}(z)} ,
    \label{eq:w_definition}
\end{equation}
with $w=-1$ corresponding to a cosmological constant.  A time-dependent
$w(z)$ modifies the late-time expansion rate through
\begin{equation}
\begin{split}
    H^2(z)=H_0^2\bigg[
    &\Omega_m(1+z)^3
    +\Omega_r(1+z)^4  \\
    &+\Omega_k(1+z)^2
    +\Omega_{\rm de} f_{\rm de}(z)
    \bigg] ,
\end{split}
\label{eq:Hz_DDE}
\end{equation}
where
\begin{equation}
    f_{\rm de}(z)=
    \exp\left[3\int_0^z \frac{1+w(z')}{1+z'}\,dz'\right].
    \label{eq:rho_de_general}
\end{equation}
This formulation is general at the background level.  It makes no
assumption about whether the physical origin of dark energy is a scalar
field, a fluid, a vacuum component, an interaction in the dark sector,
or modified gravity.  For this reason, dynamical dark energy (DDE) is
best understood first as an effective description of the expansion
history.

The CPL parameterization, $w(a)=w_0+w_a(1-a)$,
has become the standard two-parameter language for late-time DDE
\cite{Chevallier:2000qy,Linder:2002et}.  It is simple, well behaved at high
redshift compared with a linear expansion in $z$, and captures the
leading time variation of the equation of state near the present epoch.
For this form,
\begin{equation}
    f_{\rm de}(z)
    =(1+z)^{3(1+w_0+w_a)}
    \exp\left[-\frac{3w_a z}{1+z}\right].
    \label{eq:CPL_density}
\end{equation}
The point $(w_0,w_a)=(-1,0)$ is $\Lambda$CDM.  The region
$w_0>-1$ and $w_a<0$, highlighted by recent DESI joint analyses,
corresponds to an effective dark energy that can be phantom-like in
the past and quintessence-like today.  This is why the DESI-preferred
direction is often described as a phantom-crossing or
phantom-to-quintessence behavior.

\begin{figure}[H]
\centering
\includegraphics[width=0.48\textwidth]{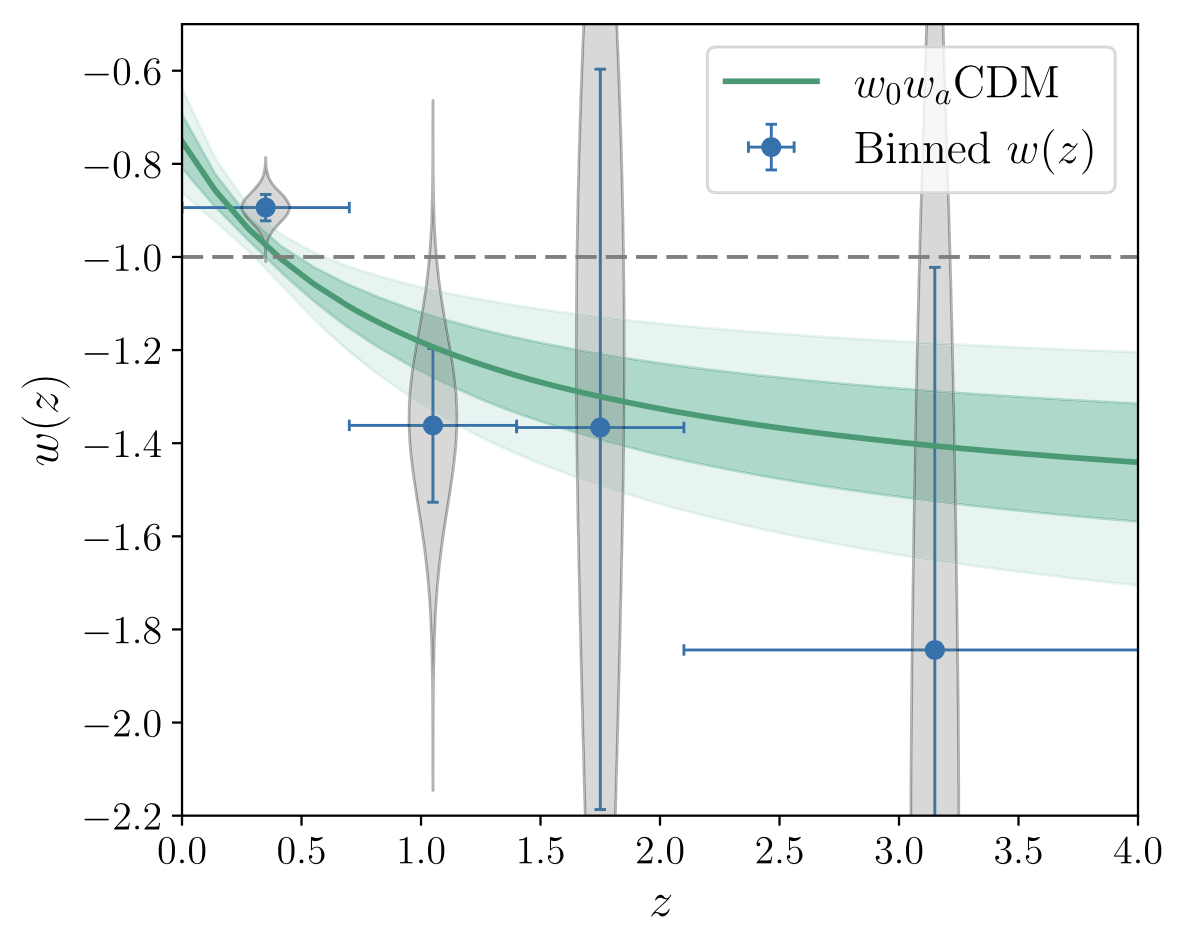}
\caption{
Redshift evolution of the dark-energy equation of state reconstructed
from DESI BAO combined with CMB and supernova data.  The green curve
and shaded regions show the $w_0w_a$CDM reconstruction, while the blue
points indicate a binned reconstruction of $w(z)$.  The gray dashed
line marks the cosmological-constant value $w=-1$.  The figure provides
a redshift-space visualization of the effective
phantom-to-quintessence trend suggested by the joint data: the
low-redshift equation of state is close to, or mildly above, $-1$,
whereas the preferred evolution moves toward $w(z)<-1$ at higher
redshift.  The large uncertainties of the binned reconstruction,
especially at high redshift, emphasize that this should be regarded as
an effective description of the expansion history rather than a direct
identification of the underlying dark-energy physics.  Reproduced from
Fig.~12 of ref.~\cite{DESI:2025zgx} with permission.
}
\label{fig:wz_desi}
\end{figure}

This effective trend can also be viewed directly in redshift space.
Figure~\ref{fig:wz_desi} compares the continuous $w_0w_a$CDM
reconstruction with a binned reconstruction of $w(z)$ from the same
DESI-based data combination.  The result illustrates why the
post-DESI preference is often described as a phantom-to-quintessence
trend: the reconstructed equation of state is close to, or mildly above,
$-1$ at low redshift, while the preferred evolution moves toward
$w(z)<-1$ at higher redshifts.  At the same time, the broad high-redshift
uncertainties show that this behavior should be interpreted as an
effective diagnostic rather than as a direct reconstruction of a
microscopic dark-energy field.

Figure~\ref{fig:wz_desi} also clarifies the role of CPL in the present
discussion.  The $w_0w_a$CDM curve provides a compact two-parameter
description of the preferred redshift evolution, while the binned
reconstruction tests whether the same qualitative behavior is imposed
by the CPL form.  The agreement between these descriptions supports the
use of CPL as a useful diagnostic parameterization.  However, neither
description specifies the perturbative properties, stability conditions
or microscopic degrees of freedom of dark energy.  The reconstructed
$w(z)$ should therefore be read as a statement about the background
expansion history, not as proof of a particular scalar-field model.

The usefulness of CPL is also its limitation.  It compresses a
potentially complex function $w(z)$ into two numbers.  It therefore
provides a convenient diagnostic plane, but it does not determine the
underlying physics.  In particular, the same best-fit values of
$(w_0,w_a)$ may represent very different theoretical possibilities:
a genuine scalar-field evolution, an effective description of
interacting dark energy, a reconstructed signature of modified gravity,
or a response to data-set inconsistency.  The interpretation of
$(w_0,w_a)$ must therefore be made with caution.  A deviation from
$(-1,0)$ is evidence for a non-$\Lambda$ expansion history, not
automatically evidence for a particular dark-energy field.

A useful starting point is canonical quintessence, in which dark energy
is a minimally coupled scalar field $\phi$ with Lagrangian
\begin{equation}
    {\cal L}_\phi = -\frac{1}{2}g^{\mu\nu}
    \partial_\mu\phi\,\partial_\nu\phi - V(\phi).
    \label{eq:quintessence_lagrangian}
\end{equation}
For a homogeneous field in a Friedmann--Lema\^{i}tre--Robertson--Walker
background,
\begin{equation}
    \rho_\phi=\frac{1}{2}\dot{\phi}^2+V(\phi),\quad
    p_\phi=\frac{1}{2}\dot{\phi}^2-V(\phi),
    \label{eq:quintessence_rhop}
\end{equation}
and hence
\begin{equation}
    w_\phi=
    \frac{\dot{\phi}^2/2-V(\phi)}
         {\dot{\phi}^2/2+V(\phi)} .
    \label{eq:quintessence_w}
\end{equation}
Provided the kinetic energy is positive and the total energy density is
positive, canonical quintessence satisfies $w_\phi\geq -1$
\cite{RatraPeebles1988,Wetterich1988,Caldwell:1997ii,
Zlatev:1998tr}.  It can realize a wide range of thawing and
freezing behaviors \cite{Caldwell:2005tm}, but it cannot smoothly
cross the phantom divide $w=-1$.  Therefore, if the DESI-preferred
phantom-crossing behavior is interpreted literally as the equation of
state of a single minimally coupled canonical scalar field, a tension
immediately appears.

The opposite possibility is phantom dark energy, for which $w<-1$
\cite{Caldwell:1999ew}.  At the level of the background expansion, phantom
energy can easily produce super-acceleration, with the dark-energy
density increasing as the Universe expands.  However, in the simplest
field-theory realization, phantom behavior is obtained by assigning the
scalar field a kinetic term with the wrong sign.  Such theories usually
contain ghost degrees of freedom and are quantum-mechanically unstable.
They may be treated as effective descriptions over a limited range of
scales and times, but they are difficult to regard as fundamental
theories without additional structure or ultraviolet completion.

The desire to realize a crossing of $w=-1$ beyond single
canonical quintessence led to the development of
quintom models, originally proposed as a dynamical
framework capable of realizing phantom-divide crossing
through multiple degrees of freedom or noncanonical
kinetic structures~\cite{Feng:2004ad,Guo:2004fq,Zhang:2005kj,Zhang:2005yz,Zhang:2006qu,Cai:2009zp,Cai:2025mas}.
In a two-field quintom
model, for example, one component behaves like quintessence and another
like phantom, allowing the total effective equation of state to cross
the phantom divide.  In noncanonical scalar-field models, such as
$k$-essence or generalized Galileon/Horndeski theories, crossing can
also occur in an effective description, although stability conditions
on scalar and tensor perturbations must be imposed
\cite{Armendariz-Picon:2000ulo,DeFelice:2010aj,DeFelice:2010nf,
Kobayashi:2011nu}.  These theories demonstrate that
phantom-crossing behavior is not logically impossible, but they also
show that it is not a trivial extension of $\Lambda$CDM.  It carries
information about the degrees of freedom and stability of the dark
sector.

Theoretical no-go results sharpen this point.  In a single perfect
fluid or single minimally coupled scalar field with a standard kinetic
term, crossing $w=-1$ generically leads to a singularity or instability
in the perturbation equations if treated naively \cite{Vikman:2004dc}.
In phenomenological DDE analyses, this issue is often handled by using
a parameterized post-Friedmann (PPF) prescription for dark-energy
perturbations near the phantom divide \cite{Hu:2007pj,
Fang:2008sn}.  Such prescriptions allow the background equation
of state to cross $-1$ without producing unphysical divergences in the
linear perturbations.  This is essential for numerical parameter
estimation, but it also reinforces the effective nature of the
description.  The PPF treatment makes the model calculable; it does not
by itself identify the microscopic origin of the crossing.

One should also distinguish between the background equation of state
and the perturbative properties of dark energy.  A background function
$w(z)$ determines $\rho_{\rm de}(z)$ and hence $H(z)$, but it does not
fully specify cosmological perturbations.  To compute CMB anisotropies,
matter clustering and lensing, one must also specify the sound speed,
anisotropic stress and possible entropy perturbations of the
dark-energy component.  For minimally coupled quintessence, the rest-frame sound speed is usually $c_s^2=1$, so dark-energy perturbations
are suppressed on subhorizon scales.  For more general fluids, scalar
fields, effective theories or modified gravity models, perturbations
can behave differently.  Therefore, two DDE models with nearly
identical $H(z)$ may predict different growth histories.  Conversely,
a phenomenological $w_0w_a$ fit may reproduce the distance data while
being agnostic about the underlying perturbation physics.

This is particularly relevant for DESI.  BAO and supernovae mainly
constrain the background expansion, while CMB lensing, weak lensing,
redshift-space distortions and galaxy clustering probe perturbations.
If the DESI preference is truly caused by a minimally coupled
dark-energy field, then the growth history should be largely determined
by the modified expansion rate, assuming general relativity.  If,
however, the apparent DDE signal originates from an interacting dark
sector or modified gravity, then the growth of structure may deviate
from the minimally coupled prediction.  Thus the distinction between
``DDE as an effective background fit'' and ``DDE as a physical
component'' becomes observationally testable.

Nonparametric reconstructions provide an important check on the CPL
description.  Instead of assuming eq.~(\ref{eq:CPL_sec2}), one may
reconstruct $w(z)$, $\rho_{\rm de}(z)$, the deceleration parameter
$q(z)$, or the Hubble rate $H(z)$ using binned functions, principal
components, Gaussian processes, splines or other basis expansions
\cite{Huterer:2002hy,Holsclaw:2010nb,
Shafieloo:2012rs,Gerardi:2019obr}.  These methods can test
whether the evidence for evolution is driven by the imposed CPL form.
They are also useful for localizing the redshift range where the
deviation from $\Lambda$CDM is most pronounced.  However,
nonparametric methods introduce their own priors through smoothing
kernels, binning choices, covariance assumptions and boundary
conditions.  They should therefore be viewed as complementary to, not
a replacement for, compact parameterizations such as CPL.

A related issue is the interpretation of the phantom divide itself.
In a true fluid model, $w=-1$ separates components whose energy density
decreases with expansion from those whose energy density increases.
In an effective reconstruction, however, the crossing of $-1$ may be a
bookkeeping artifact.  Suppose the total dark-sector density is
decomposed incorrectly into a pressureless component and a dark-energy
component.  If the pressureless component is not actually conserved,
the residual component will be assigned an effective equation of state
that may cross $-1$ even when no fundamental phantom degree of freedom
exists.  Similarly, a modified gravitational coupling can be mapped
onto an effective dark-energy density and pressure in general
relativity.  In both cases, $w_{\rm eff}(z)$ is useful as a diagnostic,
but it is not the physical equation of state of a fundamental fluid.

This observation suggests a hierarchy of interpretation.  At the first
level, DDE is a phenomenological extension of $\Lambda$CDM.  It asks
whether the distance--redshift relation requires more freedom than a
constant dark-energy density.  At the second level, DDE is a diagnostic
language.  It helps identify the redshift dependence and qualitative
form of the deviation.  At the third level, DDE becomes a physical
model only after the underlying degrees of freedom, perturbation
behavior and stability conditions are specified.  Confusing these three
levels can lead to overinterpretation.  A statistically significant
preference for $w_0w_a$CDM over $\Lambda$CDM would still not by itself
establish the existence of a canonical scalar field, a phantom field,
or a quintom sector.

The relation between DDE and the Hubble tension illustrates the same
point.  The local value of $H_0$ can be increased relative to the
CMB-inferred $\Lambda$CDM value if the distance ladder is correct and
the early-Universe sound horizon is smaller than in the standard model.
Late-time DDE changes the expansion history after recombination, but
it generally leaves the sound horizon $r_d$ unchanged.  Therefore,
ordinary late-time DDE has limited ability to resolve the Hubble
tension.  The DESI-preferred direction in the $w_0$--$w_a$ plane can
even make the comparison with local high-$H_0$ measurements more
difficult.  This does not make the DESI hint less interesting; rather,
it indicates that the late-time expansion anomaly and the Hubble
tension may not be the same problem.  If both persist, they may require
a more complex explanation involving early physics, late-time dark
sector dynamics, or both.

DDE also affects the inference of other parameters.  The matter density
$\Omega_m$, curvature $\Omega_k$, neutrino mass $\sum m_\nu$ and
dark-energy parameters are correlated through distance and growth
observables \cite{Zhang:2015uhk,Du:2024pai,Jiang:2024viw,RoyChoudhury:2024wri,Wu:2024faw}.  A more flexible $w(z)$ can broaden or shift constraints
on $\sum m_\nu$ and $S_8$, while weak lensing and CMB lensing can feed
back into the allowed DDE parameter space.  This is why post-DESI
dark-energy analyses cannot be separated cleanly from neutrino physics
and structure-growth tensions.  The question is not only whether
$w(z)$ evolves, but whether the inferred evolution improves the global
consistency of the cosmological model.

From a theoretical perspective, several broad classes of DDE models
remain viable.  Thawing quintessence models begin near $w=-1$ in the
past and evolve away from it only recently, often because Hubble
friction initially freezes the scalar field.  Freezing models evolve
toward $w=-1$ at late times, often through tracker behavior.  Early
dark energy models introduce a non-negligible dark-energy fraction
before recombination or near matter--radiation equality, primarily to
alter the sound horizon and address the Hubble tension
\cite{Doran:2006kp,Poulin:2018cxd,Wang:2024dka,Bella:2026zuk}.  Phantom or quintom-like models
can mimic the DESI-preferred crossing behavior but require careful
treatment of stability.  Holographic dark-energy models, originally motivated by
the holographic principle and later developed into a broad
phenomenological framework for late-time cosmology,
provide another representative class of dynamical dark-energy
scenarios~\cite{Li:2004rb,Cai:2007us,Zhang:2005yz,Zhang:2005hs,Zhang:2007sh,Zhang:2008mb,Li:2009bn,Li:2013dha,Wang:2016och,Li:2024qus}.  These
models are not interchangeable; they represent different assumptions
about the origin of cosmic acceleration.

The most conservative conclusion is therefore that DDE is currently
the leading effective description of the DESI-driven deviation from
$\Lambda$CDM, but not yet an identified physical theory.  Its immediate
value is diagnostic: it quantifies how the late-time expansion history
must change to fit joint data.  Its deeper value will depend on
whether the reconstructed behavior can be embedded in a stable,
predictive and observationally consistent model.  The next sections
therefore move beyond effective $w(z)$ descriptions and examine two
major physical alternatives: interactions in the dark sector and
modifications of gravity.  These frameworks can reproduce an effective
DDE signal at the background level, but they make different predictions
for perturbations and structure growth.  They are therefore essential
for turning a post-DESI parameter preference into a physical diagnosis
of the dark Universe.

Although late-time dynamical dark energy provides one possible interpretation of the DESI-era observational trends, it is important to recognize that the underlying cosmological inference is intrinsically linked to the calibration of the cosmic distance scale at much earlier epochs. In particular, BAO measurements constrain combinations such as $D_M(z)/r_d$ and $H(z)r_d$, where the sound horizon $r_d$ is determined primarily by pre-recombination physics. As a result, apparent signatures of evolving dark energy in late-time observables may, at least partially, reflect modifications of the early-Universe sector rather than genuine low-redshift dynamics alone.

This realization has significantly broadened the theoretical landscape surrounding the interpretation of DESI and related cosmological data. In addition to late-time dark-energy models, increasing attention has been devoted to early-time mechanisms capable of altering the sound horizon or modifying the expansion history near recombination. Representative examples include early dark energy (EDE), additional relativistic degrees of freedom, nonstandard recombination scenarios, and other extensions affecting the pre-CMB epoch. In many cases, such effects can mimic or partially degenerate with the phenomenology of late-time dynamical dark energy when interpreted through effective parametrizations such as CPL reconstructions.

From this perspective, the central issue may no longer be whether the equation of state of dark energy evolves at late times in isolation, but rather which sector of cosmology is ultimately responsible for the emerging observational inconsistencies. The interplay among DESI BAO measurements, supernova distances, the CMB acoustic scale, and local determinations of the Hubble constant increasingly points toward a global consistency problem involving both early- and late-Universe physics. Consequently, future progress will likely depend not only on improving individual data sets, but also on establishing a coherent framework capable of jointly testing expansion history, structure growth, sound-horizon calibration, and possible dark-sector interactions across cosmic time.

In this broader context, future observations beyond traditional geometric probes may play an increasingly important role. CMB lensing measurements provide a critical bridge between early- and late-time cosmology by simultaneously probing matter clustering, growth history, neutrino effects, and modified-gravity signatures. At the same time, possible signals of cosmic birefringence or polarization rotation --- although still under active debate --- may offer complementary windows into axion-like fields, parity-violating interactions, or other forms of dark-sector microphysics connected to dynamical dark energy. Together with gravitational-wave standard sirens, FRB cosmology, and next-generation large-scale-structure surveys, these probes may help determine whether the apparent deviations from $\Lambda$CDM originate primarily from late-time dark-energy dynamics, early-time calibration physics, or a more unified modification of the cosmological framework itself.

These considerations suggest that the interpretation of DESI-era cosmology is gradually evolving from a problem of phenomenological parametrization toward a broader program of multi-sector consistency tests. In this sense, late-time dynamical dark energy should perhaps be viewed not as an isolated hypothesis, but as one possible manifestation of a deeper restructuring of cosmological inference across different observational windows.


\section{Interacting dark energy and the dark-sector degeneracy}
\label{sec:interacting_dark_energy}

A time-dependent equation of state is the most economical way to
describe a deviation from $\Lambda$CDM at the background level.  It is
not, however, the only possible interpretation.  Since both dark matter
and dark energy are known only through their gravitational effects, it
is natural to ask whether the two dark components may exchange energy
or momentum through nongravitational interactions.  This possibility
leads to interacting dark energy (IDE), a broad class of models in
which the dark sector is not decomposed into two separately conserved
components \cite{Amendola:1999er,Farrar:2003uw,Zhang:2005rj,Zhang:2005rg,Wang:2016lxa,Giare:2024smz,Pan:2025qwy,Li:2024qso,Li:2025owk,Li:2026xaz}.

At the level of the background evolution, IDE models are commonly
written as
\begin{equation}
    \dot{\rho}_c+3H\rho_c=Q ,
    \label{eq:ide_background_cdm}
\end{equation}
\begin{equation}
    \dot{\rho}_{\rm de}
    +3H(1+w)\rho_{\rm de}=-Q ,
    \label{eq:ide_background_de}
\end{equation}
where $\rho_c$ is the cold-dark-matter density, $\rho_{\rm de}$ is the
dark-energy density, $w$ is the intrinsic dark-energy equation of
state, and $Q$ denotes the background energy-transfer rate.  The total
dark-sector energy density remains conserved, but the two components
are no longer conserved separately.  The sign convention in
eqs.~(\ref{eq:ide_background_cdm}) and
(\ref{eq:ide_background_de}) is such that $Q>0$ corresponds to energy
transfer from dark energy to cold dark matter.

This simple modification has an important consequence.  In
$\Lambda$CDM and in minimally coupled dynamical dark energy, cold dark
matter dilutes as $\rho_c\propto a^{-3}$.  In an interacting model,
this scaling is modified.  Therefore, an observer who assumes standard
cold-dark-matter dilution may incorrectly attribute the resulting
change in the expansion history to a time-dependent dark-energy
equation of state.  One can define an effective equation of state by
rewriting eq.~(\ref{eq:ide_background_de}) as if the dark-energy
component were separately conserved,
\begin{equation}
    \dot{\rho}_{\rm de}
    +3H\left(1+w_{\rm eff}\right)\rho_{\rm de}=0 ,
    \label{eq:weff_definition}
\end{equation}
which gives
\begin{equation}
    w_{\rm eff}
    =w+\frac{Q}{3H\rho_{\rm de}} .
    \label{eq:weff_IDE}
\end{equation}
Depending on the sign and redshift dependence of $Q$, the effective
equation of state $w_{\rm eff}$ can cross $-1$ even if the intrinsic
dark-energy equation of state $w$ does not.  This is one of the most
important reasons IDE models are relevant in the post-DESI era.  They
can mimic an apparent phantom-crossing behavior without requiring a
fundamental phantom field.

The same observation can be phrased more generally as a dark-sector
degeneracy.  Cosmological observations constrain the total expansion
rate $H(z)$ and the total gravitational response of matter and dark
energy.  They do not directly observe a unique split of the dark sector
into conserved cold dark matter and conserved dark energy.  A given
background expansion history may be reproduced by different choices of
$w(z)$, $Q(z)$, spatial curvature, early-Universe calibration or
modified gravity.  Therefore, a reconstructed dynamical equation of
state is not automatically a measurement of the physical pressure of
dark energy.  It may instead be an effective representation of an
incorrectly assumed dark-sector decomposition.

Phenomenological IDE models usually begin with simple choices for
$Q$.  Common examples include
\begin{equation}
    Q=\beta H\rho_c,~~ 
    Q=\beta H\rho_{\rm de},~~ 
    Q=\beta H(\rho_c+\rho_{\rm de}),
    \label{eq:simple_Q_forms}
\end{equation}
or variants in which $H$ is replaced by $H_0$, or where the coupling
strength $\beta$ varies with redshift.  Interacting vacuum models take
$w=-1$ for the intrinsic dark-energy component but allow its density to
vary through energy exchange with dark matter.  More flexible
constructions include sign-changing interactions, in which $Q$ changes
sign during cosmic evolution.  Such models are particularly interesting
after DESI because the preferred effective $w(z)$ suggests that the
late-time behavior of the dark sector may not be captured by a
constant coupling.

These phenomenological parameterizations are useful, but they also
illustrate a limitation.  The function $Q$ is not fixed by symmetry or
by a known fundamental theory.  Different choices of $Q$ can lead to
similar background distances but different perturbations and different
physical viability.  A robust IDE interpretation therefore requires
more than an improved fit to BAO and supernova data.  It requires
stability of perturbations, compatibility with CMB anisotropies,
acceptable structure growth, and ideally a microscopic origin in a
field theory or particle-physics model.

The covariant description makes this point explicit.  At the
perturbation level, one must specify the exchange of four-momentum
between dark matter and dark energy:
\begin{equation}
    \nabla_\nu T^{\mu\nu}_{c}=Q_c^\mu,~~
    \nabla_\nu T^{\mu\nu}_{\rm de}=Q_{\rm de}^\mu,~~
    Q_c^\mu+Q_{\rm de}^\mu=0 .
    \label{eq:covariant_Q}
\end{equation}
The background quantity $Q$ is only the time component of this
four-vector in the homogeneous limit.  Linear perturbations also depend
on the perturbation of the energy transfer, $\delta Q$, and on the
momentum-transfer potential.  Two models with the same background
$Q$ can have different perturbation dynamics if their momentum-transfer
prescriptions differ.  This is why IDE is not fully specified by
eqs.~(\ref{eq:ide_background_cdm}) and
(\ref{eq:ide_background_de}) alone.

The perturbation sector has historically been the most serious
technical obstacle for IDE models.  In several simple interacting-fluid
models, the standard dark-energy perturbation equations develop an
early-time large-scale instability \cite{Valiviita:2008iv}.  The problem
is not merely numerical.  It is associated with the way nonadiabatic
dark-energy pressure perturbations respond to the coupling.  For some
choices of $Q$ and $w$, superhorizon curvature perturbations grow
rapidly in the radiation era, making the model incompatible with CMB
observations.  This instability appears even when the coupling is
small, and therefore cannot be ignored in precision cosmology.

A useful diagnostic for this instability is the so-called doom factor,
which is schematically related to
\begin{equation}
    d \sim \frac{Q}{3H\rho_{\rm de}(1+w)} ,
    \label{eq:doom_factor}
\end{equation}
up to sign conventions.  The sign and magnitude of this quantity
indicate whether the coupling term behaves as an effective damping or
anti-damping contribution in the dark-energy pressure perturbation.
In traditional analyses, one often avoids the unstable region by
imposing priors on the sign of the coupling and on whether the
intrinsic dark energy lies in the phantom or non-phantom branch.  Such
stability priors make the model calculable but also introduce a
strong model-dependent restriction on the allowed parameter space.

A major step forward was the development of the
parameterized post-Friedmann (PPF) framework for
interacting dark energy, which provided a practical and
stable treatment of dark-sector perturbations across the
phantom divide and substantially broadened the viable
parameter space of interacting models~\cite{Hu:2007pj,Li:2014eha,Li:2014cee}. 
The essential idea is to avoid directly
evolving the potentially pathological dark-energy pressure perturbation
as in a standard fluid description.  Instead, one imposes physically
motivated behavior in two limits.  On superhorizon scales, the
dark-energy momentum density is related to the momentum density of the
other components.  On small scales, dark energy is taken to be
relatively smooth, so that the usual Poisson equation is recovered.
An auxiliary variable is then used to interpolate between these
limits.  This framework allows one to compute the metric and matter
perturbations stably over a broad region of IDE parameter space.

The extended PPF approach and its implementation in IDECAMB further
systematize this program \cite{Li:2023fdk}.  In a general
interacting-fluid model, the perturbation of the energy transfer and
the momentum-transfer potential can be parameterized as linear
combinations of dark-sector density and velocity perturbations.  This
allows many phenomenological IDE models to be mapped into a common
computational framework.  The resulting formalism is especially useful
for confronting IDE models with CMB, BAO, supernova, weak-lensing and
large-scale-structure data.  It also clarifies an important conceptual
point: the PPF treatment solves the effective perturbation-closure
problem, but it does not by itself prove that a chosen coupling arises
from a fundamental and stable Lagrangian.

This distinction matters for interpreting observational results.  In
background-only analyses, IDE can often fit BAO and supernova data as
well as or better than CPL dynamical dark energy.  Once perturbation
data are included, the allowed parameter space is much more restricted.
The CMB constrains the early expansion history, the matter-radiation
equality scale, the integrated Sachs--Wolfe effect, and the lensing
potential.  Redshift-space distortions constrain the growth rate
$f\sigma_8$.  Weak lensing constrains the projected matter
fluctuation amplitude and its redshift evolution.  Cluster abundances
and galaxy clustering provide further tests of structure formation.
Since IDE changes both the background dilution of dark matter and the
perturbation equations, it can be more strongly constrained than a
purely geometrical $w(z)$ model.

The same property also gives IDE a potential advantage.  Ordinary
late-time DDE mainly changes the expansion history.  IDE changes the
expansion history and the growth of structure simultaneously.  It can
therefore address correlated anomalies in $H_0$, $S_8$, CMB lensing
and low-redshift clustering in ways that minimally coupled DDE cannot.
For example, if energy transfer reduces the effective dark-matter
density at late times or modifies the growth rate, IDE may lower
$S_8$ while maintaining a good fit to geometrical data.  Conversely,
if the coupling increases the effective dark-matter abundance or
enhances clustering, it may worsen the $S_8$ tension.  The sign,
redshift dependence and perturbative realization of the interaction
are therefore decisive.

In the context of DESI, the most attractive feature of IDE is that it
can produce an effective phantom crossing without requiring a
fundamental phantom field.  Suppose the intrinsic dark energy is
vacuum-like or quintessence-like, but it exchanges energy with dark
matter.  The effective equation of state reconstructed under the
assumption of separately conserved dark matter may cross $-1$.  A
DESI-like preference for $w_0>-1$ and $w_a<0$ could then be interpreted
not as evidence for a phantom degree of freedom, but as evidence for an
evolving dark-sector interaction.  This interpretation is physically
appealing because it replaces a potentially pathological effective
fluid with a modified conservation law.  However, it is also more
demanding, because it must predict the correct perturbation behavior.

Recent post-DESI studies have explored several variants of this idea.
Analyses of simple constant-coupling IDE models generally find that
some couplings can improve the fit to BAO, CMB and supernova data, but
the statistical preference is sensitive to the coupling form and to the
choice of data sets.  Sign-changing interactions can provide more
flexibility and may better capture an apparent transition in the
effective dark-energy behavior.  Interacting vacuum models are
particularly economical because the intrinsic equation of state remains
$w=-1$ while the vacuum density evolves through the interaction.  In
all cases, however, the evidence is not yet as clean as the
phenomenological preference for $w_0w_a$CDM.  The current status is
therefore best described as follows: DESI has strengthened the
motivation for IDE as a physical interpretation of effective DDE, but
it has not selected a unique interaction model.

The relation between IDE and the Hubble tension is also subtle.  A
late-time interaction can change the inferred value of $H_0$ by
modifying the expansion history and the matter density evolution, but
it does not necessarily reduce the early-Universe sound horizon.  Some
interacting models can move the CMB-inferred $H_0$ upward or reduce
the tension with local measurements, especially if the coupling alters
the matter density at late times.  Others do not.  As with DDE, a
successful IDE explanation of the Hubble tension must preserve the fit
to BAO, supernovae, CMB anisotropies, CMB lensing and structure
growth.  It must also avoid introducing new tensions in $S_8$ or
neutrino-mass inference.  The ability of IDE to affect multiple sectors
is a strength only if the correlations move in the right direction.

One can summarize the observational distinction between DDE and IDE in
terms of geometry and growth.  A minimally coupled DDE model in general
relativity modifies $H(z)$, and the growth of matter perturbations
responds indirectly through the modified expansion rate.  An IDE model
modifies both $H(z)$ and the perturbation equations directly.  Thus,
for a fixed background expansion history, DDE and IDE may predict
different growth rates, lensing amplitudes and CMB late-time effects.
This provides a route to breaking the dark-sector degeneracy.  If
future data confirm a DESI-like deviation in geometry but find growth
fully consistent with minimally coupled DDE, the case for IDE will be
weaker.  If geometry and growth show correlated deviations from the
DDE prediction, IDE will become more compelling.

The same logic applies to model comparison.  Because IDE models
introduce new functions or parameters, an improvement in best-fit
$\chi^2$ is not sufficient.  Bayesian evidence, information criteria,
posterior predictive checks and profile likelihoods can give different
answers depending on the prior volume and the physical parameter
range.  This is especially important for interacting models, where
stability conditions may remove large parts of the nominal parameter
space.  A fair comparison should therefore specify not only the
coupling form and data sets, but also the perturbation prescription,
stability priors, sound-speed assumptions and treatment of nonlinear
scales.

From the theoretical side, a more fundamental IDE model should ideally
derive the coupling from an action.  Coupled quintessence provides one
example, in which the dark-matter particle mass depends on a scalar
field and the coupling arises from the field dependence of the dark-
matter energy-momentum tensor \cite{Amendola:1999er,Farrar:2003uw,Zhang:2005rg}.  Such models
connect the interaction to a scalar degree of freedom and make the
momentum transfer more physically constrained.  However, they must
satisfy fifth-force constraints, avoid instabilities, and remain
consistent with structure formation. Phenomenological interacting
fluids are more flexible, but their microscopic interpretation is less
clear.  The long-term viability of IDE will depend on connecting these
two levels: phenomenological flexibility and theoretical consistency.

The dark-sector degeneracy also has implications for the language used
to describe DESI.  If a joint analysis finds a preference for
$w_0w_a$CDM over $\Lambda$CDM, one should not immediately conclude that
``dark energy is a time-evolving fluid''.  A more precise statement is
that the data prefer a late-time expansion history that can be
effectively described by an evolving equation of state.  IDE is one of
the leading physical mechanisms that can generate such an effective
description.  It is especially relevant when the effective behavior
involves phantom crossing, because IDE can mimic crossing without a
fundamental phantom component.

In this sense, IDE occupies an intermediate position between simple
DDE and modified gravity.  Like DDE, it modifies the dark-energy sector
and can be described in terms of an effective equation of state at the
background level.  Like modified gravity, it can alter structure
growth in ways not determined solely by $H(z)$.  It is therefore a
natural bridge between phenomenological dark-energy reconstruction and
more radical departures from $\Lambda$CDM.  The price is complexity:
one must specify the coupling, the momentum transfer, the perturbation
closure, the stability conditions and the nonlinear behavior.

The post-DESI agenda for IDE is consequently clear.  First, identify
which classes of interactions can reproduce the DESI-preferred
late-time geometry without invoking a fundamental phantom instability.
Second, test these interactions against CMB anisotropies, CMB lensing,
redshift-space distortions, weak lensing and galaxy clustering.  Third,
determine whether the same models improve or worsen the Hubble and
$S_8$ tensions.  Fourth, embed the successful phenomenological
couplings in theoretically consistent dark-sector models.  Only after
passing these tests can an IDE model be regarded as more than an
effective fit.

\begin{table*}[!htbp]
\caption{
Candidate interpretations of a possible post-DESI deviation from
$\Lambda$CDM.  The same effective background anomaly can be described
by different phenomenological or physical mechanisms.  The decisive
tests involve not only geometry, but also perturbations, growth,
lensing, absolute distances, particle-sector consistency and robustness
against systematics.
}
\label{tab:post_desi_interpretations}
\footnotesize
\renewcommand{\arraystretch}{1.8}
\begin{tabular}{L{0.15\textwidth}L{0.17\textwidth}L{0.20\textwidth}L{0.20\textwidth}L{0.20\textwidth}}
\hline\hline
Interpretation &
Main parameter or function &
What it can explain &
Main challenge &
Key discriminating probes \\
\hline
$\Lambda$CDM plus residual systematics &
No new cosmological degree of freedom; calibration, selection or
analysis effects &
Preserves the minimal model; possible explanation if the current
preference weakens with new data &
Must explain why the apparent deviation appears coherently in joint
BAO--CMB--SNe analyses without being confirmed by independent probes &
Independent BAO and SNe samples; blind analyses; cross-survey
calibration; posterior predictive consistency tests \\

Dynamical dark energy (DDE) &
$w(z)$, commonly compressed into $(w_0,w_a)$ &
Provides the most economical effective description of a non-$\Lambda$
late-time expansion history &
CPL is diagnostic rather than fundamental; phantom crossing is
nontrivial for simple scalar fields; limited ability to resolve the
Hubble tension by itself &
BAO, SNe, CMB distance calibration; nonparametric reconstructions;
growth consistency under GR \\

Quintom and EFT-based dark energy &
Multiple fields, noncanonical kinetic terms, or EFT functions such as
$\alpha_K$, $\alpha_B$, $\alpha_M$ &
Can realize or mimic effective crossing of $w=-1$ without reducing the
description to a single canonical scalar field &
Requires stability, absence of ghosts or gradient instabilities, and
controlled perturbations over cosmological scales &
CMB anisotropies; weak lensing; RSD; sound speed and anisotropic-stress
constraints; stability priors \\

Interacting dark energy (IDE) &
Energy-momentum transfer $Q^\mu$; background coupling $Q(z)$ &
Can generate an effective phantom crossing through modified dark-sector
conservation; can affect both geometry and growth &
Perturbation stability and momentum transfer must be specified; results
depend on the coupling form and perturbation treatment &
CMB, ISW effect, CMB lensing; RSD; weak lensing; galaxy clustering;
ePPF/IDECAMB-based consistency tests \\

Modified gravity or nonminimal coupling &
$G_{\rm eff}(a,k)$, $\Sigma(a,k)$, gravitational slip $\eta(a,k)$,
Planck-mass running $\alpha_M$ &
Can interpret effective dark-energy dynamics as a change in the
relation between matter and geometry rather than as a physical fluid &
Must satisfy gravitational-wave speed constraints, screening, local
gravity tests, and growth/lensing data &
RSD, weak lensing, CMB lensing; gravitational slip; standard sirens;
GW propagation; local and astrophysical tests of gravity \\

Early-Universe calibration &
Sound horizon $r_d$, early dark energy, $N_{\rm eff}$, recombination or
pre-recombination physics &
Can address the Hubble tension more directly by changing the early
standard ruler &
Must preserve the CMB acoustic peaks, damping tail, BAO scale, matter
power spectrum and CMB lensing &
CMB temperature and polarization; CMB-S4/Simons Observatory/ACT/SPT;
BAO; full-shape clustering; BBN \\

Neutrino-sector or particle-physics extension &
$\sum m_\nu$, $N_{\rm eff}$, neutrino interactions or other light
species &
Can change growth and early-Universe calibration; directly links
dark-energy inference with particle physics &
Neutrino parameters can absorb data inconsistencies; cosmological
neutrino-mass inference is model dependent &
CMB lensing; galaxy clustering; weak lensing; 21 cm intensity mapping;
laboratory neutrino constraints \\

Multi-probe consistency framework &
No single new parameter; joint likelihoods and shared nuisance
parameters &
Tests whether the apparent signal survives across independent
geometry, growth, absolute-distance and baryon probes &
Requires robust covariance modeling, nonlinear theory, shared
systematics, open likelihoods and reproducible pipelines &
BAO, SNe, CMB, weak lensing, RSD, standard sirens, FRBs, 21 cm intensity
mapping and cross-correlations \\
\hline\hline
\end{tabular}
\end{table*}

For the present, the most conservative conclusion is that interacting
dark energy provides a physically motivated interpretation of the
effective DDE signal suggested by DESI, but not yet a definitive
replacement for $\Lambda$CDM or for phenomenological $w_0w_a$CDM.  Its
main advantage is explanatory: it can turn an apparent phantom crossing
into a consequence of energy exchange in the dark sector.  Its main
challenge is predictive consistency: the same interaction that improves
the background fit must also produce acceptable perturbations and
structure growth.  This makes IDE one of the most important directions
for post-DESI cosmology, but also one of the most demanding.

Before turning to modified gravity, it is useful to summarize the main
classes of interpretations of a possible post-DESI deviation from
$\Lambda$CDM.  The same effective background signal can be mapped onto
different physical mechanisms, and these mechanisms are distinguished
not primarily by background distances alone, but by their perturbative
behavior, their relation to cosmic tensions, and their consistency with
independent probes.  Table~\ref{tab:post_desi_interpretations}
summarizes this diagnostic hierarchy.

This comparison makes clear why modified gravity should be treated as
a distinct branch of the post-DESI diagnostic program.  Whereas DDE
modifies the effective equation of state and IDE modifies the
dark-sector conservation equations, modified gravity changes the field
equations or the mapping between matter perturbations and metric
potentials.  It therefore requires growth, lensing and gravitational-wave
observables for a meaningful test.


\section{Modified gravity and nonminimal coupling}
\label{sec:modified_gravity}

Dynamical dark energy and interacting dark energy both preserve the
basic geometrical framework of general relativity, although they modify
the dark sector.  A third possibility is more radical: the apparent
dark-energy dynamics may be a manifestation of modified gravity.  In
this view, cosmic acceleration need not be caused by a new fluid with
negative pressure.  Instead, the relation between matter, spacetime
curvature and cosmic expansion may differ from that of general
relativity on cosmological scales.  The cosmological constant problem
is then reformulated: rather than asking why the vacuum energy has its
observed value, one asks whether the large-scale gravitational field
equations themselves are being probed outside their tested regime.

The distinction between dark energy and modified gravity is subtle.
At the level of the homogeneous expansion history, a modified-gravity
model can often be rewritten as an effective dark-energy component in
general relativity.  One can move all non-Einstein terms in the field
equations to the right-hand side and interpret them as an effective
energy-momentum tensor.  This procedure yields an effective density
$\rho_{\rm eff}$, pressure $p_{\rm eff}$ and equation of state
\begin{equation}
    w_{\rm eff}(z)=\frac{p_{\rm eff}(z)}{\rho_{\rm eff}(z)} .
    \label{eq:weff_mg}
\end{equation}
The resulting $w_{\rm eff}(z)$ may evolve with time and may even cross
$-1$.  Such a crossing does not necessarily imply a phantom fluid.
It may instead reflect the time dependence of the effective Planck
mass, the scalar degree of freedom, or the relation between matter and
geometry.

This is why modified gravity is highly relevant to the DESI discussion.
If the DESI-preferred region in the $w_0$--$w_a$ plane is interpreted
literally, it suggests an effective phantom-crossing behavior.  A
minimally coupled canonical scalar field cannot easily realize this
behavior.  Nonminimal coupling and scalar-tensor gravity, however, can
generate an effective crossing without introducing a fundamental
phantom kinetic term.  Recent post-DESI analyses have therefore
examined whether the BAO preference for dynamical dark energy may be
better understood as evidence for nonminimal coupling or a
gravity-sector modification rather than as a conventional dark-energy
fluid \cite{Ye:2024ywg,Wolf:2025jed}.

A broad class of theories in which this idea can be made explicit is
scalar-tensor gravity.  In the Jordan frame, a representative action
can be written as
\begin{equation}
\begin{split}
    S=\int d^4x\sqrt{-g}\bigg[
    &\frac{1}{2}F(\phi)R
    -\frac{1}{2}Z(\phi)g^{\mu\nu}
    \partial_\mu\phi\partial_\nu\phi  \\
    &-V(\phi)
    \bigg]
    +S_m[g_{\mu\nu},\psi_m] ,
\end{split}
\label{eq:scalar_tensor_action}
\end{equation}
where $F(\phi)$ controls the nonminimal coupling between the scalar
field and the Ricci scalar, $Z(\phi)$ determines the kinetic structure,
$V(\phi)$ is the scalar potential, and matter fields $\psi_m$ are
minimally coupled to the Jordan-frame metric.  When $F(\phi)$ is
constant, the theory reduces to minimally coupled scalar-field dark
energy.  When $F(\phi)$ varies, the effective gravitational strength
and the background expansion evolve together.  The dynamics can then
mimic an effective dark-energy equation of state different from that of
the scalar field itself \cite{BransDicke1961,Uzan:1999ch,Boisseau:2000pr,
Perrotta:1999am,FujiiMaeda2003}.

A particularly well-studied example is $f(R)$ gravity, in which the
Einstein-Hilbert Lagrangian is generalized from $R$ to $R+f(R)$ or
more generally to a function of $R$.  This theory can be recast as a
scalar-tensor theory with an additional scalar degree of freedom
associated with $df/dR$ \cite{DeFelice:2010aj}.  Viable $f(R)$ models can
produce late-time acceleration while recovering general relativity in
high-density environments through screening mechanisms.  However, they
are strongly constrained by local gravity tests, galaxy clustering,
cluster abundances and weak lensing.  This illustrates a recurring
theme: modified gravity can reproduce a desired background expansion,
but its perturbations and nonlinear behavior are much harder to hide.

More generally, the effective field theory (EFT) of dark energy and
the Horndeski or beyond-Horndeski classes provide a systematic language
for single-scalar modifications of gravity with second-order or
degenerate higher-order field equations
\cite{Horndeski1974,Deffayet:2009mn,Gleyzes:2013ooa,
Bellini:2014fua,Langlois:2015cwa}.  At the level of linear
perturbations, many such theories can be characterized by a small set
of time-dependent functions, often denoted by
\begin{equation}
    \alpha_K,\quad \alpha_B,\quad \alpha_M,\quad \alpha_T ,
    \label{eq:alpha_functions}
\end{equation}
which describe, respectively, kineticity, braiding, the running of the
effective Planck mass, and the tensor speed excess
\cite{Bellini:2014fua}.  These functions determine how the scalar
degree of freedom mixes with gravity, how matter perturbations grow,
and how light is deflected by large-scale structure.  They therefore
connect the background expansion history to observables beyond
distance measurements.

The importance of perturbations can be seen through the two metric
potentials in Newtonian gauge,
\begin{equation}
    ds^2=-(1+2\Psi)dt^2+a^2(t)(1-2\Phi)d{\bf x}^2 .
    \label{eq:newtonian_metric}
\end{equation}
In general relativity with minimally coupled dark energy and negligible
anisotropic stress, $\Phi=\Psi$ on subhorizon linear scales.  In
modified gravity, this equality can be violated.  It is common to
parameterize departures from general relativity through an effective
Newton constant $\mu(a,k)$ and a lensing modification $\Sigma(a,k)$:
\begin{equation}
    k^2\Psi=-4\pi G a^2 \mu(a,k)\rho_m\Delta_m ,
    \label{eq:mu_parameter}
\end{equation}
\begin{equation}
    k^2(\Phi+\Psi)=-8\pi G a^2 \Sigma(a,k)\rho_m\Delta_m .
    \label{eq:sigma_parameter}
\end{equation}
Here $\Delta_m$ is the comoving matter density perturbation.  The
function $\mu$ controls the force felt by nonrelativistic matter, while
$\Sigma$ controls the lensing potential.  Redshift-space distortions
mainly probe $\mu$ through the growth rate, whereas weak lensing and
CMB lensing probe $\Sigma$.  This separation is central to testing
whether a DESI-like background anomaly is caused by dark-energy
dynamics or by modified gravity \cite{Zhang:2007nk,
Daniel:2010ky,Bean:2010zq,Joyce:2014kja}.

The gravitational slip parameter,
\begin{equation}
    \eta(a,k)\equiv \frac{\Phi}{\Psi},
    \label{eq:slip_parameter}
\end{equation}
offers another way to express the same idea.  In minimally coupled
dark energy within general relativity, $\eta\simeq 1$ at late times on
linear subhorizon scales.  A significant departure from unity would be
a strong indication of modified gravity or exotic stress in the dark
sector.  Since BAO and supernovae are primarily sensitive to the
background geometry, they do not directly measure $\eta$.  Therefore,
the interpretation of DESI requires growth and lensing observables.
A background-only detection of $w_{\rm eff}\neq -1$ is not sufficient
to distinguish between DDE, IDE and MG.

Gravitational waves have introduced an additional and powerful
constraint on modified gravity.  The multimessenger observation of a
binary neutron-star merger, with gravitational waves and electromagnetic
radiation arriving nearly simultaneously, established that the speed of
gravitational waves is extremely close to the speed of light at low
redshift \cite{LIGOScientific:2017vwq}.  This result strongly restricts
large regions of Horndeski-like theory space in which the tensor speed
differs from unity \cite{Baker:2017hug,Creminelli:2017sry,
Ezquiaga:2017ekz,Lombriser:2015sxa}.  In the EFT
language, it implies that $\alpha_T$ must be very small at late times,
at least under the assumption that the gravitational-wave constraint
applies directly to the cosmological background.  Modified-gravity
models invoked to explain DESI must therefore live in the surviving
theory space, typically involving conformal couplings, Planck-mass
running, braiding or carefully screened scalar sectors rather than
large tensor-speed deviations.

The running of the effective Planck mass is especially relevant to
nonminimal coupling.  If the coefficient of the Ricci scalar varies
with time, the gravitational strength controlling the background
evolution and perturbations changes.  The Planck-mass run rate is often
defined as
\begin{equation}
    \alpha_M \equiv \frac{d\ln M_*^2}{d\ln a},
    \label{eq:alphaM}
\end{equation}
where $M_*^2$ is the effective Planck mass.  A nonzero $\alpha_M$ can
modify luminosity distances, the growth of structure and gravitational-
wave propagation.  It can also lead to an effective equation of state
that appears phantom-like even when the underlying scalar field is not
a phantom.  However, $\alpha_M$ is constrained by CMB data, large-scale
structure, local measurements of Newton's constant, and standard-siren
distances \cite{Bellini:2014fua,Linder:2018jil,
Belgacem:2017ihm,Saltas:2014dha}.

Screening mechanisms are essential for the viability of many modified-
gravity theories.  Cosmological modifications must be large enough to
affect the expansion or growth on large scales, but small enough to
evade stringent tests in the Solar System and laboratory.  Chameleon,
symmetron and Vainshtein screening are three major examples
\cite{Khoury:2003aq,Hinterbichler:2010es,
Vainshtein1972,Nicolis:2008in}.  Screening
introduces nonlinear environmental dependence, making the connection
between linear cosmological parameters and astrophysical observables
more complex.  A modified-gravity explanation of the DESI signal must
therefore be consistent not only with linear cosmology, but also with
screened local gravity, galaxy dynamics and cluster-scale tests.

From the observational point of view, the central distinction between
DDE and MG lies in the relation between geometry and growth.  In
general relativity with minimally coupled dark energy, once $H(z)$,
$\Omega_m$ and the initial perturbation amplitude are specified, the
linear growth history is essentially fixed.  In modified gravity, the
growth history can depart from this prediction even for the same
background expansion.  This means that two models with nearly identical
BAO and supernova distances may predict different values of
$f\sigma_8$, weak-lensing shear correlations, CMB lensing power, galaxy
cluster abundances and ISW correlations.  These observables are
therefore the key to breaking the background degeneracy.

This logic can be made explicit through the linear growth equation for
matter perturbations.  In general relativity and on subhorizon scales,
the matter density contrast approximately satisfies
\begin{equation}
    \ddot{\delta}_m+2H\dot{\delta}_m
    -4\pi G\rho_m\delta_m=0 .
    \label{eq:growth_GR}
\end{equation}
In a modified-gravity parameterization, this becomes
\begin{equation}
    \ddot{\delta}_m+2H\dot{\delta}_m
    -4\pi G_{\rm eff}(a,k)\rho_m\delta_m=0 ,
    \label{eq:growth_MG}
\end{equation}
where $G_{\rm eff}=G\mu(a,k)$.  A DESI-like change in $H(z)$ affects
the friction term in both equations.  Modified gravity also changes
the source term.  Therefore, a comparison between distances and growth
can determine whether the data require only a modified expansion
history or a modified gravitational law.

This comparison is becoming increasingly powerful.  DESI provides BAO
distances and, through full-shape and redshift-space-distortion
analyses, information on the growth of structure.  Weak-lensing surveys
such as DES, KiDS, HSC and future Rubin/Euclid/Roman/CSST observations
measure the lensing potential over a broad redshift range.  CMB lensing
constrains the integrated matter distribution to higher redshifts.
Cluster counts and peculiar velocities provide additional growth
information.  Cross-correlations among these probes can test whether
the same gravitational potentials are responsible for galaxy motions
and light deflection.  This is precisely the regime in which modified
gravity differs most clearly from minimally coupled DDE.

A major challenge is that growth data currently contain their own
tensions and systematics.  Weak-lensing measurements depend on shear
calibration, photometric redshifts, intrinsic alignments and baryonic
feedback.  Redshift-space distortions require modeling of nonlinear
velocities, galaxy bias and survey selection.  CMB lensing is affected
by foregrounds and calibration.  Cluster abundances depend on mass
calibration and baryonic physics.  Because modified gravity often
produces scale-dependent and redshift-dependent effects, incorrect
modeling of nonlinear scales can mimic or hide new physics.  Therefore,
a convincing MG interpretation of DESI will require conservative scale
cuts, robust nonlinear modeling and consistency across independent
growth probes.

Nonminimal coupling after DESI should be understood in this broader
context.  The appeal of such models is that they can generate an
effective phantom crossing without invoking a fundamental phantom
fluid.  They also provide a field-theoretic framework in which the
deviation from $\Lambda$CDM is connected to the evolution of a scalar
degree of freedom and the effective gravitational strength.  Their
weakness is that they are much more constrained than a background
$w_0w_a$ fit.  They must satisfy stability conditions, gravitational-
wave speed constraints, screening requirements, local tests of gravity,
and growth measurements.  The model space that survives all of these
requirements is narrower than the space suggested by background
distances alone.

It is useful to compare the three interpretations discussed so far.
A phenomenological DDE model asks whether the distance data prefer
$w(z)\neq -1$.  An IDE model asks whether the apparent $w(z)$ can be
explained by a modified conservation law in the dark sector.  A MG
model asks whether the apparent $w(z)$ reflects a modification of the
gravitational field equations.  All three can reproduce similar
background expansion histories.  Their predictions diverge in
perturbations.  DDE modifies growth mainly through $H(z)$; IDE modifies
both $H(z)$ and the dark-matter perturbation equations; MG modifies
the relation between matter perturbations and metric potentials.  This
hierarchy makes growth data the natural discriminator.

The post-DESI role of modified gravity is therefore not to replace DDE
as the simplest fit, but to provide a physical alternative when the
effective behavior is difficult to realize with conventional dark
energy.  If future data confirm a robust phantom-crossing effective
equation of state while growth remains consistent with general
relativity, then a carefully constructed DDE or IDE model may be
favored.  If the same data also indicate departures in the gravitational
slip, lensing potential or growth rate that cannot be explained by
DDE or IDE, modified gravity will become more compelling.  Conversely,
if growth data remain tightly consistent with general relativity, the
allowed space of MG explanations will shrink even if the background
preference for evolving dark energy persists.

A final point concerns model comparison.  Modified-gravity theories
often contain more functional freedom than CPL dark energy.  A better
fit to the data is therefore not sufficient.  One must ask whether the
improvement is robust under prior choices, stability conditions and
scale cuts, and whether it survives in Bayesian evidence or posterior
predictive checks.  In addition, because MG effects can be scale
dependent, comparing them with a two-parameter $w_0w_a$ model using
only background data is not a fair test of their physical content.
The comparison must include perturbations and the observables for which
modified gravity makes distinctive predictions.

The conservative conclusion is that modified gravity remains a
well-motivated but demanding interpretation of the post-DESI dark-
energy hints.  Its main advantage is conceptual: it can turn an
effective phantom crossing into a consequence of a changing relation
between matter and geometry, rather than a pathological dark-energy
fluid.  Its main challenge is observational: the same modification must
pass local gravity tests, gravitational-wave constraints and
large-scale-structure measurements.  As the next generation of surveys
combines geometry and growth with unprecedented precision, the
distinction between effective dark energy and modified gravity will
become one of the central tests of the cosmological standard model.


\section{Cosmic tensions as consistency tests: $H_0$, $S_8$, and neutrino mass}
\label{sec:cosmic_tensions}

The post-DESI discussion of dark energy cannot be separated from the
broader network of cosmological tensions.  The Hubble tension, the
$S_8$ tension, and the cosmological inference of neutrino mass are
often discussed as distinct problems.  In practice, they are different
projections of the same global inference problem.  The parameters
$H_0$, $\Omega_m$, $\sigma_8$, $\sum m_\nu$, $w_0$, $w_a$, spatial
curvature and possible dark-sector interactions are correlated through
the same CMB, BAO, supernova, lensing and galaxy-clustering
likelihoods.  A model introduced to improve one tension can easily
worsen another.  Conversely, a model that modestly improves several
apparently unrelated tensions may be more physically interesting than
one that dramatically improves only a single parameter discrepancy.

This perspective changes the role of cosmic tensions.  They should not
be viewed merely as anomalies to be removed.  They are consistency
tests of the cosmological framework.  A successful extension of
$\Lambda$CDM must not only lower the statistical discrepancy in one
number; it must improve the consistency of the full set of observables
without introducing theoretical pathologies or excessive parameter
freedom.  DESI has made this requirement more stringent.  Its BAO
measurements sharpen the late-time geometrical constraints, while CMB,
supernova and lensing data determine whether the same modification can
remain compatible with early-Universe calibration and structure growth.

\subsection{The Hubble tension after DESI}

The Hubble tension is the most prominent example of a cosmic
consistency problem.  Within flat $\Lambda$CDM, the CMB determines the
angular size of the acoustic scale with extremely high precision.  The
observed angular scale,
\begin{equation}
    \theta_*=\frac{r_*}{D_M(z_*)},
    \label{eq:theta_star}
\end{equation}
relates the comoving sound horizon at photon decoupling, $r_*$, to the
comoving angular diameter distance to last scattering, $D_M(z_*)$.
Together with the physical matter and baryon densities, this relation
strongly constrains $H_0$ under the assumption of standard early- and
late-time physics \cite{Planck:2018vyg}.  Local distance-ladder
measurements, calibrated by Cepheids and type Ia supernovae, prefer a
significantly higher value of $H_0$ \cite{Riess:2021jrx}.  Independent
late-time methods, including the tip of the red-giant branch, strong-lensing time delays and standard sirens, provide important cross-checks,
although they do not yet yield a fully settled picture
\cite{Freedman:2021ahq,H0LiCOW:2019pvv,LIGOScientific:2017adf,Wang:2021kxc}.

BAO measurements make the structure of the problem especially clear.
At low redshift, BAO constrains distances in units of the sound horizon
at the baryon drag epoch, $r_d$.  The combination of BAO and supernovae
therefore measures an inverse distance ladder.  Roughly speaking, many
late-time distance data constrain combinations close to
\begin{equation}
    H_0 r_d ,
    \label{eq:H0rd}
\end{equation}
rather than $H_0$ and $r_d$ independently.  If one wants to raise
$H_0$ while preserving BAO distances, a natural route is to reduce
$r_d$.  This is why many proposed solutions to the Hubble tension
modify the pre-recombination Universe, for example through early dark
energy, additional relativistic degrees of freedom, modified
recombination, or interactions before recombination
\cite{Knox:2019rjx,Schoneberg:2021qvd,Poulin:2018cxd,Bella:2026zuk}.  Late-time dark
energy, by contrast, modifies the expansion history after
recombination but usually leaves the sound horizon unchanged.

This distinction is central for interpreting DESI.  The DESI
preference for an evolving dark-energy equation of state, when combined
with CMB and supernova data, primarily reflects a possible mismatch in
the late-time distance--redshift relation.  It is not, by itself, a
solution to the Hubble tension.  In the CPL description, the
DESI-preferred region often lies near $w_0>-1$ and $w_a<0$, corresponding
to an effective phantom-to-quintessence evolution.  This direction can
improve the fit to DESI BAO, CMB and supernova data, but it does not
generically raise the CMB-inferred $H_0$ to the local distance-ladder
value.  In some analyses, imposing a local high-$H_0$ prior weakens the
evidence for the DESI-preferred dynamical dark-energy behavior, rather
than strengthening it \cite{DESI:2025zgx,DESI:2025fii,
Pang:2025lvh}.

The result is a triangular tension among early-Universe calibration,
late-time geometrical distances and local absolute-distance
measurements.  One corner is the CMB-calibrated sound horizon.  A
second corner is the BAO--supernova distance ladder sharpened by DESI.
A third corner is the local distance ladder.  A purely late-time
modification can move one side of the triangle, but it cannot easily
change the early sound horizon.  A purely early-time modification can
raise $H_0$ by reducing $r_d$, but it must still fit DESI BAO,
supernovae, CMB lensing and the matter power spectrum.  A local
systematic explanation must account for the consistency or inconsistency
among Cepheids, TRGB, Mira variables, surface-brightness fluctuations,
strong lenses and standard sirens.  Thus the Hubble tension after DESI
is not simpler; it is more diagnostic.

This point has a direct consequence for model building.  A viable
post-DESI solution to the Hubble tension cannot be judged by the
posterior mean of $H_0$ alone.  It must preserve the CMB acoustic peaks,
the damping tail, the BAO scale, supernova relative distances,
structure-growth measurements and lensing observables.  Early dark
energy is instructive in this regard.  It can reduce $r_d$ and raise
the CMB-inferred $H_0$, but the allowed parameter space is constrained
by CMB data, large-scale structure and the shape of the matter power
spectrum \cite{Poulin:2018cxd,Hill:2020osr,SPT-3G:2021eoc,
Smith:2022hwi}.  Similarly, interacting dark-sector models can shift
$H_0$ through modified matter dilution or late-time energy transfer,
but they must also satisfy perturbation stability and growth
constraints.  The Hubble tension is therefore a filter on dark-energy
models, not merely a target for parameter adjustment.

\subsection{The $S_8$ tension and the geometry--growth connection}

The second major consistency test involves the amplitude of matter
clustering.  The parameter
\begin{equation}
    S_8=\sigma_8\left(\frac{\Omega_m}{0.3}\right)^{1/2}
    \label{eq:S8}
\end{equation}
summarizes the approximate degeneracy direction of many weak-lensing
surveys.  CMB data interpreted within $\Lambda$CDM tend to prefer a
somewhat higher value of $S_8$ than several low-redshift weak-lensing
measurements \cite{Planck:2018vyg,Heymans:2020gsg,DES:2021wwk,
Sugiyama:2023fzm}.  The statistical significance of this tension depends on
the data set, scale cuts, intrinsic-alignment modeling, baryonic
feedback, photometric-redshift calibration and the chosen summary
statistic.  Nevertheless, it is an important stress test because it
involves structure growth rather than only background distances.


{Recent weak-lensing results have added further nuance to the current
status of the $S_8$ tension. The recent KiDS-Legacy analysis obtains
an $S_8$ value consistent with the Planck result, with a difference of
only $0.73\sigma$~\cite{Wright:2025xka}, while the full six-year DES dataset still
yields a lower clustering amplitude, with a $2.6\sigma$ difference
relative to the CMB constraint~\cite{DES:2026fyc}. These results indicate that the
significance of the $S_8$ discrepancy remains dependent on the data
set and analysis choices, while recent measurements have weakened the
evidence for interpreting it as a persistent and universal tension.
Nevertheless, the remaining differences among low-redshift growth
measurements make $S_8$ an important consistency test between the
CMB-inferred cosmological framework and the late-time growth of
structure.}

For dark-energy physics, $S_8$ is crucial because it distinguishes
models that share similar expansion histories.  In minimally coupled
DDE within general relativity, the growth of matter perturbations is
modified mainly through the Hubble friction term and the time evolution
of $\Omega_m(a)$.  In IDE, the dark-matter continuity and Euler
equations can be modified directly by the coupling.  In modified
gravity, the Poisson equation and the relation between the metric
potentials can change.  Therefore, two models that fit DESI BAO and
supernova distances equally well may predict different values of
$f\sigma_8$, weak-lensing shear correlations, CMB lensing and cluster
abundances.

This observation turns the $S_8$ tension into a diagnostic tool.  If a
model improves the DESI geometrical fit but increases the predicted
clustering amplitude, it becomes less attractive.  If it reduces
$S_8$ without spoiling the CMB and BAO fits, it becomes more
interesting.  Interacting dark energy is especially relevant here
because energy transfer in the dark sector can change both the
background matter density and the perturbation growth rate
\cite{Zhang:2005rg,Li:2013bya,Li:2015vla,Wang:2016lxa,DiValentino:2019ffd,Li:2024qso,Li:2025owk,Li:2026xaz}.  Modified
gravity can also lower or raise the growth amplitude by changing the
effective Newton constant or the lensing potential
\cite{Joyce:2014kja,Bellini:2014fua}.  However, such modifications
are tightly constrained by redshift-space distortions, CMB lensing,
galaxy clustering and local gravity tests.

The growth rate measured by redshift-space distortions is often
expressed as
\begin{equation}
    f\sigma_8(z)=
    \frac{d\ln D(z)}{d\ln a}\,\sigma_8(z),
    \label{eq:fsigma8}
\end{equation}
where $D(z)$ is the linear growth factor.  This observable links the
velocity field of galaxies to the growth of matter perturbations.
Unlike weak lensing, which is sensitive to the lensing potential
$\Phi+\Psi$, redshift-space distortions mainly probe the potential
that governs nonrelativistic motion.  The comparison between
$f\sigma_8$ and weak lensing can therefore test gravitational slip and
dark-sector interactions.  DESI full-shape and RSD measurements,
combined with Euclid, Rubin, Roman, CSST and future radio surveys, will
be essential for distinguishing a purely geometrical DDE interpretation
from IDE or modified gravity.


{These complementary probes are already providing nontrivial constraints on the growth sector. DESI full-shape galaxy-clustering analyses, including RSD information, yield a matter-fluctuation amplitude of $\sigma_8=0.842\pm0.034$ within $\Lambda$CDM, broadly consistent with CMB-based expectations. Importantly, in joint analyses of dynamical dark energy, the inclusion of full-shape information does not eliminate the preference for $w_0>-1$ and $w_a<0$ found from combinations of DESI, CMB, and supernova data~\cite{DESI:2024hhd}. At the same time, full-shape measurements also place strong constraints on departures from general relativity. When combined with CMB and weak-lensing information, phenomenological modified-gravity parameters remain consistent with their general-relativistic values. CMB-lensing measurements provide a complementary test over a broad redshift range. 
Recent joint ACT, SPT, and Planck CMB-lensing analyses obtain
$S_8^{\rm CMBL}\equiv \sigma_8(\Omega_m/0.3)^{0.25}
=0.825^{+0.015}_{-0.013}$, corresponding to a $1.6\%$
determination of this CMB-lensing-optimized growth-amplitude
combination, and find the result to be fully consistent with
the $\Lambda$CDM prediction inferred from the primary CMB \cite{ACT:2025qjh}.
Weak-lensing measurements present a somewhat less uniform picture. The recent KiDS-Legacy analysis is broadly consistent with the Planck-inferred clustering amplitude, whereas DESY6 continues to favor a somewhat lower value~\cite{Wright:2025xka,DES:2026fyc}. For IDE, growth and lensing measurements provide particularly important additional constraints because dark-sector interactions can directly modify the evolution of matter perturbations \cite{Tsedrik:2025cwc}. Taken together, present RSD, full-shape, weak-lensing, and CMB-lensing measurements are already narrowing the viable parameter space of DDE, IDE, and modified-gravity interpretations. However, they do not yet reveal a coherent departure in the growth sector that uniquely selects any one of these possibilities.}


The $S_8$ tension also interacts with the Hubble tension.  Some early-Universe solutions to the Hubble tension increase the matter clustering
amplitude or shift the matter power spectrum in a direction that
worsens $S_8$.  Conversely, models that reduce $S_8$ through late-time
suppression of growth may not raise $H_0$.  This trade-off is one of
the main reasons why a single simple extension of $\Lambda$CDM has not
yet resolved all tensions \cite{Guo:2018ans}.  A successful model must move in the right
direction in both the geometry sector and the growth sector.

\subsection{Neutrino mass as a model-dependent cosmological inference}

The sum of neutrino masses, $\sum m_\nu$, is another important
consistency test.  Neutrino oscillation experiments establish that at
least two neutrino mass eigenstates are nonzero, implying a minimum
value of $\sum m_\nu$ that depends on the mass ordering.  Cosmology is
sensitive to the absolute mass scale because massive neutrinos
contribute to the energy density and suppress structure growth below
their free-streaming scale \cite{Lesgourgues:2006nd,
Lesgourgues:2012uu}.  In $\Lambda$CDM, CMB, BAO and large-scale-structure data provide some of the strongest upper limits on
$\sum m_\nu$.

However, cosmological neutrino-mass constraints are not independent of
the assumed dark-energy model.  Massive neutrinos are correlated with
$\Omega_m$, $H_0$, $\sigma_8$, the lensing amplitude and the late-time
expansion history.  Allowing $w(z)$ to vary can broaden or shift the
posterior for $\sum m_\nu$.  Interacting dark energy and modified
gravity can further change the mapping between neutrino mass and
structure growth.  Therefore, a cosmological upper limit or preference
for neutrino mass should always be interpreted within the model used to
derive it \cite{Zhang:2015uhk,Guo:2017hea,Feng:2017nss,Guo:2018gyo,Feng:2019jqa,Feng:2026pzs,Du:2024pai}.

DESI has made this issue more visible.  In some analyses of DESI BAO
and full-shape data, the best-fit effective neutrino mass in a
$\Lambda$CDM-like framework can be driven toward formally negative
values \cite{Elbers:2025vlz}.  Negative neutrino mass is, of course,
unphysical.  Its appearance is better understood as a diagnostic of
internal data tension or model incompleteness: the parameter is being
used mathematically to absorb a mismatch among observables.  When
additional freedom in the dark-energy sector or weak-lensing
information is included, the inferred preference for positive neutrino
mass can change \cite{Du:2025xes}.  This illustrates
why neutrino mass, dark energy and structure growth should be analyzed
together.

A useful way to understand the degeneracy is through the suppression
of the matter power spectrum.  For small neutrino fractions, the
approximate suppression at scales below the free-streaming scale is
often estimated as
\begin{equation}
    \frac{\Delta P_m}{P_m}\sim -8 f_\nu ,
    \qquad
    f_\nu=\frac{\Omega_\nu}{\Omega_m},
    \label{eq:neutrino_suppression}
\end{equation}
where
\begin{equation}
    \Omega_\nu h^2 \simeq \frac{\sum m_\nu}{93.14\,{\rm eV}} .
    \label{eq:omega_nu}
\end{equation}
A lower observed clustering amplitude can therefore be accommodated by
larger neutrino masses, by lower primordial amplitude, by different
matter density, by modified dark-energy evolution, by interactions in
the dark sector, or by modified gravity.  The same data feature may be
projected onto different physical parameters depending on the model
basis.  This is precisely why post-DESI analyses should avoid treating
$\sum m_\nu$ as an isolated add-on to $\Lambda$CDM.

The connection between neutrino mass and the Hubble tension is also
nontrivial.  In minimal $\Lambda$CDM, increasing $\sum m_\nu$ generally
tends to lower the CMB-inferred $H_0$, worsening the Hubble tension.
In extended dark-energy models, this correlation can be weakened or
reversed depending on the parameterization and data combination.  In
models with early dark energy or additional relativistic species,
neutrino-sector parameters can also affect the sound horizon and the
radiation density.  Thus neutrino physics participates in both the
early calibration problem and the late growth problem.

Future surveys will improve this situation in two ways.  First,
CMB-S4, Simons Observatory, ACT and SPT will sharpen CMB lensing and
small-scale anisotropy measurements, improving constraints on
$\sum m_\nu$ and $N_{\rm eff}$ \cite{SimonsObservatory:2018koc,
CMB-S4:2016ple}.  Second, galaxy clustering, weak lensing and 21 cm
intensity mapping will measure the scale-dependent suppression of
growth over a wide redshift range.  If a positive neutrino mass
detection emerges consistently across different probes and remains
stable under dark-energy extensions, it will represent a major
intersection of cosmology and particle physics.  If it appears only in
specific dark-energy parameterizations or data combinations, it should
be interpreted as a clue to model degeneracy rather than as a robust
mass measurement.

\subsection{A global view of model success}

The three examples above illustrate a common principle: new physics
should be judged by global consistency, not by isolated improvement.
For a model $\mathcal{M}$, the relevant question is not whether
\begin{equation}
    \Delta\chi^2
    =\chi^2_{\Lambda{\rm CDM}}-\chi^2_{\mathcal{M}}
    \label{eq:delta_chi2}
\end{equation}
is positive for one data combination.  The question is whether the
improvement is robust, physically interpretable and statistically
meaningful after accounting for additional parameters, prior volume,
stability conditions and data-set consistency.  A model that improves
DESI BAO+CMB+SN but worsens CMB lensing or weak lensing may not be a
true improvement.  A model that raises $H_0$ but worsens $S_8$ faces a
different version of the same problem.  A model that prefers positive
neutrino mass only because it absorbs residual data tension may be
misleading.

Different statistical tools address different aspects of this problem.
Information criteria penalize parameter number, Bayesian evidence
penalizes prior volume, profile likelihoods reduce prior sensitivity,
and posterior predictive checks ask whether a model that fits one data
set predicts another.  For post-DESI cosmology, posterior predictive
consistency may be particularly useful.  One can ask, for example,
whether a model fitted to CMB and DESI predicts the observed supernova
Hubble diagram; whether a model fitted to geometry predicts weak
lensing and RSD; or whether a model fitted to early-Universe data
predicts standard-siren distances.  Such tests directly address the
physical question: does the model describe the same Universe across
different probes?

This viewpoint also clarifies why data combinations must be handled
carefully.  Combining mildly inconsistent data sets can produce an
apparently strong preference for an extended model even if the
extension is only absorbing systematics.  Conversely, excluding a data
set because it is in tension can hide real new physics.  The appropriate
response is not to choose data sets opportunistically, but to examine
how the inference changes as each probe is added.  The stability of the
result under changes in supernova compilation, CMB likelihood,
weak-lensing scale cuts, BAO reconstruction and galaxy-clustering
modeling is itself part of the evidence.

In the post-DESI era, one can organize model assessment around four
questions.  First, does the model improve the late-time geometrical fit
relative to $\Lambda$CDM?  Second, does it preserve or improve the fit
to early-Universe calibration, including the CMB acoustic scale,
damping tail and lensing?  Third, does it predict a growth history
consistent with weak lensing, RSD, clusters and CMB lensing?  Fourth,
does it yield physically sensible particle-sector parameters, including
positive neutrino mass and acceptable radiation density?  A model that
answers all four questions positively deserves serious attention even
if its improvement in any single statistic is modest.  A model that
answers only one question should be treated with caution.

This global perspective is especially important for DDE, IDE and
modified gravity.  DDE is economical and directly tied to background
distances, but it may not solve $H_0$ and may not address $S_8$.
IDE can modify geometry and growth simultaneously, but it faces
perturbation stability and model-dependence issues.  Modified gravity
can explain effective phantom behavior through changes in the
gravitational sector, but it must satisfy gravitational-wave, screening
and local gravity constraints.  None of these frameworks should be
judged only by how well it fits DESI.  DESI identifies the problem;
the full cosmological data network must diagnose its origin.

The current evidence therefore supports a cautious but forward-looking
conclusion.  The cosmological constant remains viable, but it is no
longer sufficient to consider only its success within a narrow data
combination.  The late-time expansion history, local distance scale,
growth of structure and neutrino sector now form a coupled set of
precision tests.  If the DESI hint of evolving dark energy persists,
its physical interpretation will depend on how these tests converge.
If they point in different directions, the solution may involve more
than one ingredient or a reassessment of systematics.  Either way, the
post-DESI problem is not simply to measure $w_0$ and $w_a$ more
accurately.  It is to determine whether a single coherent physical
framework can explain the geometry, growth and particle content of the
Universe.


\section{Future observational probes and cosmological consistency tests}

The interpretation of the DESI-era preference for departures
from $\Lambda$CDM ultimately depends on whether the same
physical picture remains consistent across multiple observational
windows. A central lesson emerging from current analyses is
that geometrical measurements alone are insufficient to uniquely
identify the origin of the apparent deviations. Different physical
mechanisms --- including late-time dynamical dark energy,
interacting dark sectors, modified gravity, early-time sound-horizon
modifications, massive neutrinos and residual observational
systematics --- can often produce partially degenerate signatures
in the background expansion history. Future progress will therefore
depend less on improving a single cosmological parameter and
more on constructing a network of mutually constraining
consistency tests across geometry, structure growth, absolute
distance calibration and matter clustering \cite{Weinberg_2013,LSSTDarkEnergyScience:2018jkl}.

This perspective shifts the role of future surveys. The key
question is no longer simply whether an experiment can reduce
the error bar on $(w_0,w_a)$, but whether different classes of
observations converge toward a coherent physical interpretation.
In this sense, post-DESI cosmology is gradually evolving from
parameter estimation toward multi-sector model diagnosis.

\begin{figure}[H]
\centering
\includegraphics[width=0.48\textwidth]{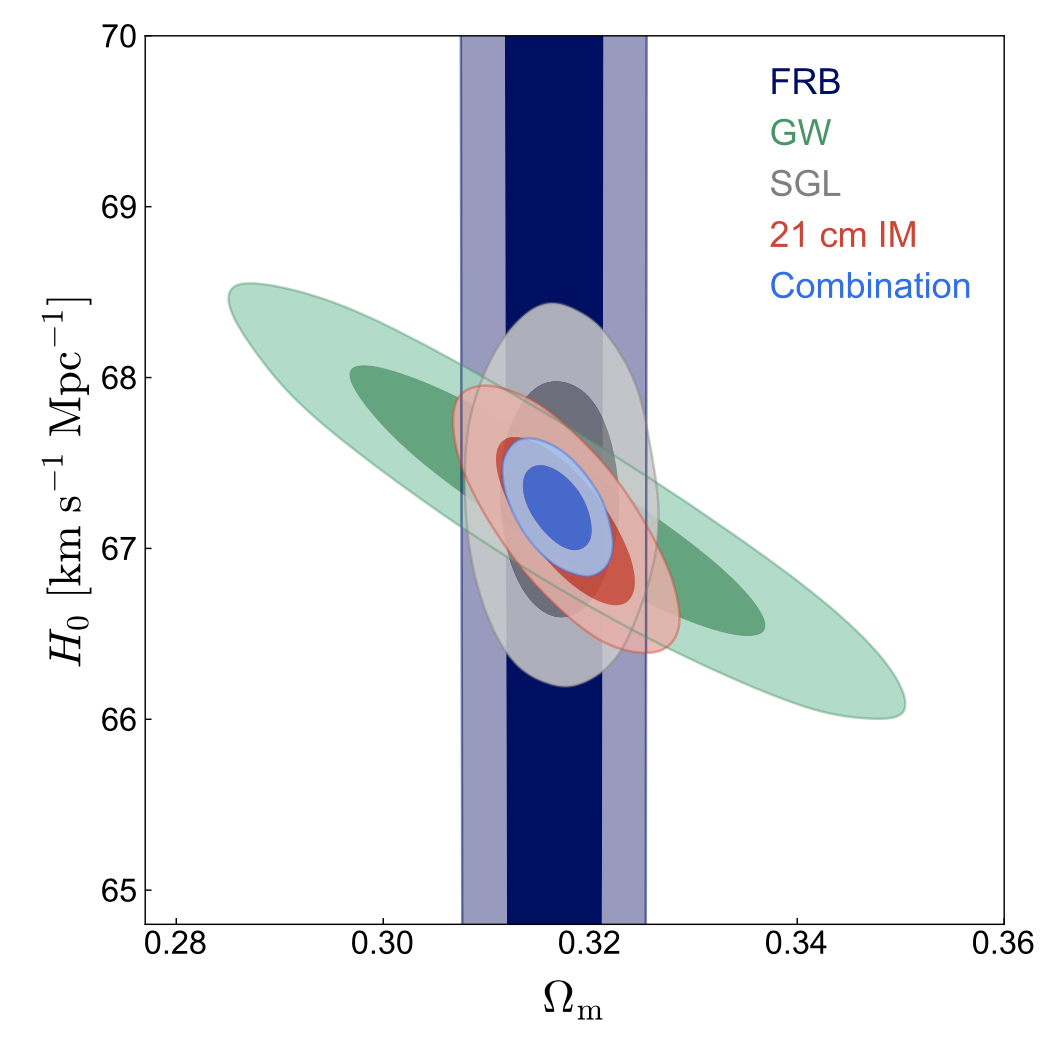}
\caption{
Forecasted constraints in the $\Omega_m$--$H_0$ plane from four
late-Universe cosmological probes: fast radio bursts (FRBs),
gravitational-wave standard sirens (GW), strong gravitational
lensing (SGL) and 21 cm intensity mapping (21 cm IM). The
contours illustrate the complementarity among these probes:
each probe has a different degeneracy direction, and their
combination substantially improves the constraint on $H_0$ and
$\Omega_m$. This complementarity is central to post-DESI dark-
energy diagnosis, because independent late-Universe probes
can test whether the expansion history inferred from BAO,
CMB and supernova data is consistent with absolute-distance,
radio and multi-messenger measurements. Reproduced from
the left panel of Fig. 6 of ref.~\cite{Wu:2022dgy} with permission.
}
\label{fig:future}
\end{figure}

The importance of complementarity can be illustrated by
late-Universe probes that do not rely on the same physical
calibration as CMB-calibrated BAO or the traditional distance
ladder. Figure~\ref{fig:future} shows forecasted constraints in
the $\Omega_m$--$H_0$ plane from four promising probes:
fast radio bursts, gravitational-wave standard sirens, strong
gravitational lensing and 21 cm intensity mapping. The
individual probes have markedly different degeneracy directions,
while their combination substantially reduces the allowed
parameter region. This example illustrates why future
dark-energy constraints should not be assessed by statistical
precision alone: probes based on different physical observables
can intersect nearly orthogonally and therefore test whether
the late-time expansion history inferred from BAO, CMB and
supernova data is consistent with independent absolute-distance,
radio and multi-messenger measurements.

The broader complementarity among future probes can be
summarized more explicitly in terms of the physical degeneracies
they help break. While Figure~\ref{fig:future} illustrates one
concrete example in the $\Omega_m$--$H_0$ plane, different
observational sectors are sensitive to different combinations of
expansion history, structure growth, calibration physics and
dark-sector dynamics. As summarized in
Table~\ref{tab:future_probes}, the future observational program
is increasingly becoming a coordinated system of cross-checks
rather than a sequence of isolated measurements.

\begin{table*}[ht]
\centering
\caption{
Future cosmological probes and the primary physical
degeneracies they help break in post-DESI cosmology.
The table emphasizes the complementary roles of geometry,
growth, calibration and matter-distribution observables in
distinguishing among dynamical dark energy, interacting dark
energy, modified gravity and early-time calibration physics.
}
\label{tab:future_probes}
\renewcommand{\arraystretch}{1.25}
\footnotesize
\begin{tabular}{L{3.2cm} L{4.2cm} L{5.4cm} L{3.8cm}}
\hline\hline

\textbf{Probe class} &
\textbf{Primary sensitivity} &
\textbf{Main degeneracies constrained} &
\textbf{Most relevant for} \\

\hline

Geometry probes
(BAO, SN, AP, CC)
&
Expansion history,
distance-redshift relation,
$H(z)$
&
Late-time DDE versus sound-horizon calibration;
background-level degeneracies among DDE, IDE and MG
&
Reconstructing cosmic expansion history \\

\hline

Growth probes
(WL, RSD, clustering,
cluster abundance,
CMB lensing)
&
Matter perturbations,
growth rate,
lensing potential,
structure formation
&
DDE versus IDE versus MG;
growth suppression from neutrino mass;
scale-dependent gravity modifications
&
Testing perturbation dynamics and gravity \\

\hline

Absolute-distance probes
(GW standard sirens,
time-delay lensing)
&
Calibration-independent
distance measurements,
absolute distance ladder
&
Late-time expansion versus early-time calibration;
sound-horizon degeneracy;
$H_0$ consistency
&
Independent tests of cosmic distance calibration \\

\hline

Baryon-distribution probes
(FRBs, 21-cm intensity mapping)
&
Diffuse baryon distribution,
large-scale matter field,
integrated electron density
&
Matter-growth consistency;
baryon feedback versus cosmological effects;
large-scale clustering evolution
&
Mapping baryons and large-scale structure \\

\hline

Cross-correlations and
multi-probe analyses
&
Joint consistency among
geometry, growth,
lensing and calibration sectors
&
Hidden parameter degeneracies;
model-dependent systematics;
sector-dependent tensions
&
Global consistency tests of cosmological models \\

\hline\hline
\end{tabular}
\end{table*}

\subsection{Geometry probes}

Geometrical probes remain the primary observational foundation
for reconstructing the late-time expansion history. These include
baryon acoustic oscillations, type Ia supernovae, cosmic
chronometers, Alcock--Paczynski distortions and other
distance-based observables. Future surveys such as DESI,
Euclid, Roman and Rubin LSST will substantially improve the
precision of expansion-history measurements over a broad
redshift range \cite{DESI:2016fyo,DESI:2025zgx,LSSTScience:2009jmu,EUCLID:2011zbd,Spergel:2015sza}.

The power of geometrical probes lies in their direct sensitivity
to $H(z)$ and integrated distance measures. If the DESI
preference for an evolving equation of state reflects genuine
late-time dark-energy dynamics, future high-precision BAO and
supernova observations should reveal a stable and reproducible
deviation pattern across independent data sets and redshift
ranges. Improved redshift coverage may also clarify whether the
preferred evolution resembles smooth thawing quintessence,
phantom crossing, oscillatory behavior or more abrupt
transitions.

At the same time, geometry alone cannot uniquely determine
the underlying physics. Background expansion histories can
often be reproduced by multiple physically distinct models.
Late-time dynamical dark energy modifies the expansion rate
directly through an evolving equation of state. Interacting dark
energy changes the effective matter dilution history. Modified
gravity may mimic evolving dark energy at the background
level while altering perturbation growth. Early-time
modifications such as early dark energy or recombination-scale
physics change the sound horizon calibration entering BAO
measurements. Consequently, even extremely precise
geometrical constraints may remain partially degenerate in the
absence of complementary probes.

This limitation is especially important in the context of DESI.
BAO observables depend simultaneously on the late-time
expansion history and on the calibration scale inherited from
the early Universe. Future geometrical surveys must therefore
be interpreted jointly with CMB measurements and with
independent absolute-distance probes. The critical issue is not
simply whether $w(z)$ deviates from $-1$, but whether the
entire distance ladder remains internally self-consistent across
different epochs and observational sectors.

\subsection{Growth probes}

Measurements of structure growth provide one of the most
important routes for breaking the degeneracies that remain at
the background level. Weak gravitational lensing, redshift-space
distortions, galaxy clustering, cluster abundance and CMB
lensing directly probe the evolution of matter perturbations and
the gravitational response of large-scale structure
\cite{Kaiser:1987qv,DES:2021wwk,DESI:2024jxi,SimonsObservatory:2018koc,CMB-S4:2016ple,LSSTDarkEnergyScience:2018jkl,Euclid:2019clj}. As indicated schematically in Table~\ref{tab:future_probes},
growth observables are particularly important because they
probe perturbation dynamics directly, thereby breaking several
degeneracies that remain unresolved at the background level.

This distinction is crucial because many models that produce
similar expansion histories predict different perturbation
dynamics. In minimally coupled dynamical dark-energy models
within general relativity, the growth of structure responds mainly
through the modified background expansion rate. In interacting
dark-energy models, the perturbation equations are altered
directly through energy-momentum transfer between dark matter
and dark energy. In modified-gravity scenarios, the relation
between matter perturbations and metric perturbations may
itself be modified. Consequently, geometry and growth together
provide a powerful diagnostic combination.

Future weak-lensing surveys from Rubin LSST, Euclid and
Roman are expected to improve constraints on the matter
fluctuation amplitude, growth rate and lensing potential
substantially \cite{LSSTDarkEnergyScience:2018jkl,Euclid:2019clj,Wenzl:2021rrq}. At the same time, DESI full-shape and
redshift-space-distortion measurements will probe the evolution
of $f\sigma_8$ with unprecedented precision. Cross-correlations
among galaxy clustering, weak lensing and CMB lensing will
further improve sensitivity to possible scale-dependent or
redshift-dependent departures from standard structure growth.

The relation between DESI-era dark-energy anomalies and the
$S_8$ tension makes this observational direction particularly
important. Some interacting dark-energy or modified-gravity
models can simultaneously modify both the expansion history
and the growth of structure, potentially alleviating correlated
late-time tensions. Conversely, if future growth measurements
remain fully consistent with minimally coupled dark energy
while geometry continues to favor evolving $w(z)$, the case for
interacting dark sectors or modified gravity would weaken
substantially.

Growth probes are also closely connected to neutrino physics.
Massive neutrinos suppress small-scale structure growth and
therefore introduce additional degeneracies with dynamical dark
energy, interacting dark energy and modified gravity. Future
lensing and clustering measurements will play an essential role
in determining whether apparent neutrino-mass signals remain
stable under extensions beyond $\Lambda$CDM
\cite{Elbers:2025vlz,Euclid:2024imf}. In this sense, neutrino inference itself has become
part of the broader consistency problem in post-DESI
cosmology.

\subsection{Absolute-distance probes}

One of the most important limitations of traditional cosmological
distance measurements is their reliance on calibration ladders.
BAO measurements require the sound horizon scale inherited
from the early Universe, while supernova distances require
low-redshift calibration. Independent absolute-distance probes
therefore provide a critical route toward testing whether current
cosmological tensions originate primarily from late-time
expansion physics or from early-time calibration effects.

Gravitational-wave standard sirens are particularly important in
this context \cite{Schutz1986,LIGOScientific:2017adf,Zhang:2019ylr,Jin:2025dvf}. Compact-binary mergers provide direct
luminosity-distance measurements without relying on the
traditional cosmic distance ladder. When electromagnetic
counterparts or statistical host-galaxy identifications are
available, standard sirens can independently determine the
distance-redshift relation and constrain the Hubble constant.

Future third-generation gravitational-wave detectors such as
Einstein Telescope and Cosmic Explorer may achieve
sub-percent precision on $H_0$ and significantly improve
constraints on the expansion history at intermediate redshifts
\cite{Zhang:2018byx,Zhang:2019loq,Jin:2020hmc,Zhang:2019ylr,Jin:2025dvf,ET:2025xjr}. Since standard sirens do not depend on the sound
horizon calibration, they offer a particularly clean test of the
early-time versus late-time interpretation problem discussed in
previous sections.

Strong-lensing time-delay cosmography provides another important absolute-distance probe \cite{H0LiCOW:2019pvv,Treu:2022aqp}. Time-delay
distances are sensitive to both geometry and lens modeling, and
therefore provide an observationally independent cross-check of
the distance ladder. Future improvements in lens modeling,
high-resolution imaging and larger lens samples may help
determine whether current discrepancies among local and
high-redshift measurements reflect calibration systematics or
new cosmological physics.

Absolute-distance probes are especially valuable because they
connect directly to one of the central conceptual questions raised
by DESI: whether the apparent deviations from $\Lambda$CDM
originate from modifications to the late-time expansion history,
from changes to the early-Universe calibration scale, or from a
combination of both.

\subsection{Baryon-distribution probes}

An important new observational direction involves probes of the
diffuse baryon distribution and the large-scale matter field.
Fast radio bursts and 21-cm intensity mapping are particularly
promising examples. 

Fast radio bursts probe the integrated free-electron column
density along the line of sight through their dispersion measures \cite{Deng:2014zpa,Macquart:2020lln}.
With sufficiently large samples and reliable host-galaxy
identifications, FRBs can trace the cosmic baryon distribution,
the ionized intergalactic medium and the large-scale matter
field over a broad redshift range. Since FRB dispersion
measures depend on the integrated baryon content rather than
directly on standard-candle calibration, they provide an
interesting complementary probe of late-time cosmology.

Future FRB surveys may help constrain baryon feedback,
matter clustering and cosmic expansion simultaneously
\cite{Walters:2017afr,Jaroszynski:2018vgh,Zhao:2020ole,Zhao:2022bpd,Qiu:2021cww,Zhang:2023gye,Zhang:2024rra,Sharma:2025uij}. Cross-correlations between FRBs and galaxy surveys could also provide new tests of structure growth and dark-sector physics \cite{Wang:2025ibv}.
Although FRB cosmology is still developing, it is
becoming increasingly relevant in the broader context of
multi-probe consistency tests.

21-cm intensity mapping offers another potentially powerful
probe of large-scale structure and cosmic evolution
\cite{Chang:2007xk,Chang:2010jp,CHIME:2022kvg,CHIME:2025cee}. Future surveys such as SKA may map the
three-dimensional matter distribution over enormous cosmological
volumes and redshift ranges \cite{Bull:2014rha,Santos:2015gra,Xu:2020uws}. These measurements could improve
constraints on baryon acoustic oscillations, redshift-space
distortions and the growth of structure while providing
additional sensitivity to early-Universe physics and neutrino
mass \cite{Villaescusa-Navarro:2016vsg,Wu:2021vfz,Wu:2022jkf,Zhang:2019ipd}.

The importance of these emerging probes lies not only in raw
precision, but also in their partial independence from the
systematics and calibration assumptions that affect traditional
distance measurements. They therefore broaden the range of
consistency relations available for testing the cosmological
framework.

\subsection{Cross-correlations and global consistency tests}

Ultimately, the interpretation of DESI-era cosmology will depend
not on any single observational probe, but on whether different
cosmological sectors converge toward a mutually consistent
physical picture. This is gradually transforming the structure of
cosmological inference itself.

The observational structure summarized in
Table~\ref{tab:future_probes} therefore illustrates a broader
transition in cosmological inference: future progress will depend
increasingly on the consistency among multiple observational
sectors rather than on any single preferred measurement alone.

In the $\Lambda$CDM era, cosmological parameter estimation
was often dominated by a relatively small number of global
parameters constrained jointly by CMB, BAO and supernova
data. In the post-DESI era, the situation is becoming more
complex. Different classes of observations probe different
combinations of geometry, growth, calibration physics and
dark-sector interactions. The critical question is therefore no
longer simply whether a model improves the fit to one data set,
but whether it produces a globally coherent explanation across
multiple observational sectors simultaneously.

This shift naturally elevates the importance of multi-probe
likelihood analyses, cross-correlations and internal consistency
tests \cite{Heymans:2020gsg,DES:2021wwk,Wu:2022dgy}. Weak lensing and galaxy clustering constrain
growth and matter fluctuations. CMB lensing connects early-
and late-time structure formation. Gravitational-wave sirens
probe absolute distances independently of the sound horizon.
FRBs and 21-cm surveys probe diffuse baryons and large-scale
matter distributions. Cross-correlations among these observables
may reveal inconsistencies that remain hidden in isolated
single-probe analyses.

The same logic also applies to model discrimination. A viable
physical explanation of DESI-era anomalies must simultaneously
reproduce the background expansion history, structure-growth
measurements, CMB anisotropies, lensing amplitudes, neutrino
constraints and distance-calibration consistency. Models that fit
only one observational sector while creating tensions elsewhere
will become increasingly difficult to sustain as future data
improve.

This emerging observational structure has an important
conceptual implication. Future cosmology may ultimately be
defined less by the search for a single preferred extension of
$\Lambda$CDM than by the development of a broad network of
precision consistency tests capable of diagnosing where, and in
what manner, the standard cosmological framework begins to
fail. In this sense, the long-term legacy of DESI may not be the
discovery of a particular dark-energy model, but the transition
from phenomenological parameter fitting toward a more global
and internally connected understanding of cosmological
physics.

\section{Data science, likelihoods, and reproducibility}
\label{sec:data_science}

The post-DESI dark-energy problem is not limited by data volume alone.
It is increasingly limited by the ability to combine heterogeneous
data sets in a statistically consistent, theoretically flexible and
reproducible way.  BAO, supernovae, CMB anisotropies, CMB lensing,
weak lensing, galaxy clustering, redshift-space distortions, clusters,
standard sirens, fast radio bursts and 21 cm intensity mapping are
not independent measurements of a single number.  They are different
observational projections of the same underlying cosmological model,
each with its own selection effects, calibration uncertainties,
covariance structure, astrophysical foregrounds and theoretical
modeling assumptions.  The next stage of dark-energy research will
therefore require not only more precise observations, but also a more
mature statistical infrastructure for multi-probe inference.

This requirement is already visible in the interpretation of DESI.
The evidence for dynamical dark energy is not a statement from DESI BAO
alone; it emerges from joint analyses involving BAO, CMB and supernova
data.  Its significance depends on the supernova sample, the CMB
likelihood, the assumed dark-energy parameterization, the treatment of
neutrino mass, and the statistical criterion used to compare models.
This does not weaken the importance of the result.  Rather, it shows
that future claims about dark energy will be claims about global
inference.  A robust detection of new physics must survive changes in
data combinations, nuisance-parameter treatments, likelihood
implementations and theoretical modeling choices.

\subsection{Joint likelihoods and shared systematics}

The basic object in precision cosmology is the likelihood,
\begin{equation}
    {\cal L}({\bf d}|\boldsymbol{\theta},\boldsymbol{\eta}),
    \label{eq:likelihood}
\end{equation}
where ${\bf d}$ denotes the data vector, $\boldsymbol{\theta}$ denotes
cosmological parameters, and $\boldsymbol{\eta}$ denotes nuisance
parameters describing calibration, astrophysical and instrumental
uncertainties.  In a multi-probe analysis, the data vector may include
CMB power spectra, BAO distances, supernova magnitudes, weak-lensing
correlation functions, galaxy-clustering multipoles, RSD measurements,
standard-siren distances, FRB dispersion measures and 21 cm power
spectra.  The full likelihood should account for covariance both
within and across these probes:
\begin{equation}
    -2\ln{\cal L}
    =
    \left[{\bf d}-{\bf m}(\boldsymbol{\theta},\boldsymbol{\eta})\right]^T
    {\bf C}^{-1}
    \left[{\bf d}-{\bf m}(\boldsymbol{\theta},\boldsymbol{\eta})\right]
    +\cdots ,
    \label{eq:gaussian_likelihood}
\end{equation}
where ${\bf m}$ is the theoretical prediction and ${\bf C}$ is the
covariance matrix.  The ellipsis indicates non-Gaussian corrections,
selection functions, calibration priors and other terms that are often
essential in real analyses.

A common approximation is to multiply separate likelihoods from
different probes.  This is justified only when the data sets are
statistically independent and their systematics are uncorrelated.  In
future surveys this assumption will often fail.  Photometric-redshift
uncertainties affect weak lensing, galaxy clustering and cluster
cosmology.  Shear calibration affects cosmic shear and galaxy--galaxy
lensing.  Galaxy bias affects clustering, RSD and cross-correlations.
Baryonic feedback affects weak lensing, cluster abundances and small-
scale clustering.  Supernova calibration errors propagate into the
relative distance ladder.  CMB foregrounds can affect lensing and
small-scale anisotropy constraints.  Radio foregrounds affect 21 cm
intensity mapping.  Galaxy-catalog incompleteness affects dark
standard sirens.  Treating these effects as independent can produce
overconfident constraints or artificial evidence for new physics.

The post-DESI era therefore calls for joint likelihoods with shared
nuisance parameters.  Such likelihoods should allow calibration
uncertainties, selection functions and astrophysical systematics to
propagate consistently across probes.  They should also permit
posterior predictive tests: a model fitted to one subset of data should
be used to predict another subset before all data are combined.  This
is particularly important when data sets are mildly inconsistent.  A
combined likelihood can produce a strong preference for an extended
model because the extension absorbs a data-set mismatch.  Posterior
predictive checks can reveal whether the model truly explains the data
or merely interpolates between inconsistent measurements.

\subsection{Theory pipelines and model flexibility}

Theoretical predictions are another limiting factor.  Standard
Boltzmann codes such as CAMB and CLASS have made high-precision
cosmological inference possible by computing CMB anisotropies, matter
power spectra and background observables efficiently and accurately
\cite{Lewis:1999bs,Blas:2011rf}.  Parameter-estimation frameworks such as CosmoMC,
MontePython, Cobaya, CosmoSIS and related tools provide the sampling
and likelihood infrastructure used in many modern analyses
\cite{Lewis:2002ah,Audren:2012wb,Torrado:2020dgo,Zuntz:2014csq,Lewis:2019xzd}.  These tools form
the computational foundation of precision cosmology.

However, the post-DESI problem requires greater model flexibility.
DDE, IDE, modified gravity, early dark energy, massive neutrinos,
nonstandard radiation, curvature and possible changes in the sound
horizon must often be explored simultaneously.  Specialized extensions
therefore play a crucial role.  PPF modules allow stable treatment of
dark-energy perturbations across the phantom divide
\cite{Fang:2008sn}.  IDECAMB implements broad classes of
interacting dark-energy models within CAMB using an extended PPF
framework \cite{Li:2023fdk}.  EFTCAMB, hi\_class and related
codes implement effective-field-theory or Horndeski-like descriptions
of dark energy and modified gravity \cite{Hu:2013twa,Zumalacarregui:2016pph}.  Early-dark-energy modules, massive-neutrino treatments and nonlinear
emulators extend the range of physical models that can be confronted
with data.

These developments are essential because the distinction between DDE,
IDE and MG is partly a distinction between perturbation prescriptions.
Two models can share the same background $H(z)$ but differ in the
evolution of matter perturbations, metric potentials, lensing and
CMB anisotropies.  A fair comparison therefore requires codes that
implement the perturbations consistently, use the same conventions,
and have been cross-validated against independent implementations.
Disagreements between codes can otherwise masquerade as physical
differences between models.

Model flexibility also raises the danger of parameter proliferation.
A sufficiently flexible function $w(z)$, $Q(z)$ or $\mu(a,k)$ can
often fit a data set better than $\Lambda$CDM.  The question is whether
the additional freedom corresponds to physical insight.  This requires
clear separation between diagnostic parameterizations and physical
models.  Diagnostic functions are useful for identifying where and how
the data deviate from $\Lambda$CDM.  Physical models must additionally
satisfy stability, causality, local-gravity, early-Universe and
structure-formation constraints.  Analysis pipelines should make this
distinction explicit.

\subsection{Nonlinear modeling and emulators}

Much of the information in future surveys lies beyond the strictly
linear regime.  Weak lensing, galaxy clustering, cluster abundances and
21 cm intensity mapping all require modeling of nonlinear structure
formation.  Nonlinear corrections depend on baryonic feedback, galaxy
bias, massive neutrinos, redshift-space distortions and, in extended
models, modified gravity or dark-sector interactions.  Inaccurate
nonlinear modeling can bias dark-energy constraints or create apparent
tensions between probes.

A conservative response is to impose scale cuts, using only scales for
which theory predictions are robust.  This reduces the risk of bias but
also discards statistical power.  A more ambitious response is to
develop accurate nonlinear models and emulators.  Simulation-based
emulators can interpolate over high-dimensional parameter spaces using
ensembles of $N$-body, hydrodynamical or approximate simulations
\cite{Heitmann:2013bra,Euclid:2018mlb,Giri:2021qin}.  Effective-field-theory
approaches to large-scale structure provide analytic control over
mildly nonlinear clustering and bias \cite{Baumann:2010tm}.  Hybrid
approaches combine perturbation theory, simulations and empirical
calibrations.

For post-DESI dark energy, nonlinear modeling must be extended beyond
$\Lambda$CDM.  Massive neutrinos, DDE, IDE and MG can all change the
growth history and nonlinear power spectrum.  Modified gravity may
introduce scale-dependent growth and screening.  Interacting dark
energy can modify halo formation and matter clustering.  Baryonic
feedback may be degenerate with changes in $S_8$ or neutrino mass.
Therefore, nonlinear emulators calibrated only on $\Lambda$CDM may be
insufficient for robust model comparison.  Future analyses should
either restrict themselves to conservative scales or use simulations
and emulators that cover the relevant extended-model space.

Machine learning can play an important role, but it must be used with
care.  Neural networks, normalizing flows, diffusion models and other
simulation-based inference tools can accelerate likelihood evaluation,
emulate complex observables and capture non-Gaussian posterior
structures \cite{Cranmer:2019eaq,Alsing:2017var,NormalizingFlowsCosmo}.
They may be particularly useful for FRB cosmology, 21 cm foreground
removal, gravitational-wave parameter inference and joint inference
from high-dimensional summary statistics.  However, algorithmic
flexibility introduces its own risks: training-set mismatch,
extrapolation error, hidden priors and loss of interpretability.
Machine-learning methods should therefore be validated with blind
tests, injection studies and comparisons with traditional pipelines.

\subsection{Model comparison and evidence}

A central challenge in post-DESI cosmology is deciding when an
extension of $\Lambda$CDM is actually favored.  A lower best-fit
$\chi^2$ is not enough.  Extended models usually contain additional
parameters or functions, and they can improve the fit simply by
absorbing noise or data-set inconsistency.  Several statistical tools
are commonly used to address this issue.

Information criteria such as the Akaike information criterion (AIC) and the
Bayesian information criterion (BIC) penalize the number of parameters:
\begin{equation}
    {\rm AIC}=\chi^2_{\rm min}+2k ,
    \qquad
    {\rm BIC}=\chi^2_{\rm min}+k\ln N ,
    \label{eq:AIC_BIC}
\end{equation}
where $k$ is the number of parameters and $N$ is the effective number
of data points.  These criteria are simple and useful, but they do not
fully capture prior-volume effects or parameter degeneracies.  Bayesian
evidence,
\begin{equation}
    Z=\int d\boldsymbol{\theta}\,
    {\cal L}({\bf d}|\boldsymbol{\theta})\,
    \pi(\boldsymbol{\theta}),
    \label{eq:evidence}
\end{equation}
provides a principled comparison between models by integrating the
likelihood over the prior.  It naturally penalizes unused parameter
volume, but it depends on the choice of priors.  Profile likelihoods
reduce some prior dependence by maximizing over nuisance parameters,
but they do not provide the same probabilistic interpretation as the
Bayesian evidence.  Posterior predictive checks ask whether a model
that fits one part of the data predicts another part correctly.

For dark energy, no single statistic should dominate.  The evidence
for DDE, IDE or MG may depend on prior choices, stability conditions,
parameter boundaries and data combinations.  For example, allowing
phantom crossing in $w_0w_a$CDM introduces a different prior volume
from restricting to canonical quintessence.  IDE stability conditions
can remove large parts of the formal parameter space.  MG models may
have functional priors on time-dependent EFT parameters.  Therefore,
model-comparison results should be reported together with the physical
priors that define the model.

This is especially important for claims of ``strong evidence'' for
new dark-sector physics.  A statement such as ``DDE is favored at
$4\sigma$'' or ``IDE is preferred by the Bayesian evidence'' is
meaningful only after specifying the data sets, parameterization,
priors, perturbation treatment, nuisance-parameter model and
statistical criterion.  The same data can support different conclusions
under different assumptions.  Transparent reporting of these
assumptions is therefore a scientific necessity, not a technical
detail.

\subsection{Blind analyses and robustness tests}

Blinding has become standard in many precision cosmology analyses.
The purpose is to prevent unconscious choices in data selection,
calibration, scale cuts or modeling from being influenced by whether
the result agrees with expectations.  In dark-energy research, blinding
is particularly important because deviations from $\Lambda$CDM are
small and can be affected by many analysis choices.  Weak-lensing and
supernova collaborations have already adopted various blinding
procedures, and similar strategies are increasingly important for BAO,
RSD, CMB lensing and multi-probe analyses \cite{DES:2021wwk,DES:2024jxu,
KiDS:2020suj}.

Robustness tests should be treated as part of the main result.  For a
post-DESI dark-energy analysis, one should ask how the inferred
preference changes under different supernova compilations, CMB
likelihoods, BAO reconstruction choices, weak-lensing scale cuts,
intrinsic-alignment models, baryonic-feedback prescriptions, neutrino-mass assumptions and curvature priors.  A signal that appears only in
one narrow data combination or one nuisance model may still be
interesting, but it should not be interpreted as a discovery.  A signal
that persists across independent probes and reasonable analysis choices
is much more compelling.

Consistency between independent pipelines is equally important.  The
same model should be analyzed with different Boltzmann codes, samplers
and likelihood implementations where possible.  For example, a DDE
analysis can be cross-checked between CAMB and CLASS-based pipelines.
An IDE analysis using IDECAMB should be compared with independent
implementations if available.  An MG analysis using EFTCAMB or
hi\_class should be tested against limiting cases where the theory
reduces to $\Lambda$CDM or quintessence.  These checks are essential
for ensuring that a claimed deviation is not a code artifact.

\subsection{Open data and reproducibility}

Reproducibility is not only an ideal of scientific practice; it is a
requirement for interpreting small deviations from $\Lambda$CDM.  A
future claim of dynamical dark energy will need to be verified by
independent groups using independent pipelines.  This requires public
or well-documented likelihoods, covariance matrices, mock catalogs,
window functions, selection functions, calibration priors and analysis
codes.  DESI, Planck, ACT, SPT, DES, KiDS and other collaborations have
already established important precedents for releasing data products
and likelihoods.  Future multi-probe dark-energy analyses should
continue and expand this practice.

Mock catalogs are particularly important.  They allow validation of
covariance estimates, survey masks, selection functions, BAO
reconstruction, RSD modeling, photometric-redshift calibration and
systematic mitigation.  For extended models, mocks should not be
limited to $\Lambda$CDM.  They should include DDE, IDE, MG, massive
neutrinos and early-dark-energy scenarios when these models are being
tested.  Otherwise, pipelines may be validated only on the model they
are designed to challenge.

Reproducibility also requires clear version control.  Cosmological
inference depends on code versions, likelihood versions, calibration
files, data cuts and nuisance priors.  A small change in any of these
can shift constraints when the target signal is at the few-sigma level.
Archiving analysis environments, using containerized workflows and
documenting random seeds and sampling settings can help make results
auditable.  These practices may seem technical, but they are essential
for claims about new physics.

\subsection{Toward a global dark-energy analysis platform}

The natural endpoint of these developments is a global dark-energy
analysis platform that can combine optical, radio, CMB and
gravitational-wave probes within a common statistical framework.  Such
a platform should have several features.  It should support multiple
Boltzmann solvers and theory modules, including $\Lambda$CDM, DDE, IDE,
MG, early dark energy and massive neutrinos.  It should include
likelihoods for CMB, BAO, supernovae, weak lensing, galaxy clustering,
RSD, clusters, standard sirens, FRBs and 21 cm intensity mapping.  It
should propagate shared systematics across probes.  It should allow
posterior predictive tests and model comparison.  It should be open
enough for independent validation and flexible enough for new physics.

Such a platform would not replace collaboration-specific pipelines.
Instead, it would provide a common layer for cross-probe consistency
tests.  Different collaborations will continue to optimize their own
data reductions and likelihoods.  A global platform would allow the
community to ask higher-level questions: Which probes drive the
preference for DDE?  Does an IDE model that fits DESI also fit CMB
lensing and weak lensing?  Does an MG model that produces effective
phantom crossing survive gravitational-wave constraints?  Does adding
FRBs or standard sirens support the same value of $H_0$?  These are
precisely the questions that define post-DESI cosmology.

Data science is therefore not an auxiliary part of dark-energy
research.  It is part of the physics.  The difference between a
statistical fluctuation, a systematic error and a genuine new component
of the Universe may be decided by likelihood construction, covariance
modeling, perturbation treatment, nonlinear emulation and
reproducibility.  As the field moves from precision measurement to
physical diagnosis, the credibility of any future discovery will
depend as much on the robustness of the analysis framework as on the
size of the telescope.


\section{Outlook: a decision tree for the next decade}
\label{sec:outlook}

The post-DESI dark-energy problem can be viewed as a decision tree.
The present data do not yet determine a unique physical explanation,
but they have clarified the questions that future observations must
answer.  The first question is whether the hint of a non-$\Lambda$
late-time expansion history persists.  The second is whether the
deviation, if confirmed, is confined to background geometry or is also
seen in structure growth.  The third is whether the same framework can
simultaneously address the Hubble tension, the $S_8$ tension and
cosmological neutrino-mass inference.  The fourth is whether the
preferred model has a stable and predictive theoretical realization.

\begin{figure*}[t]
\centering
\includegraphics[width=0.95\textwidth]{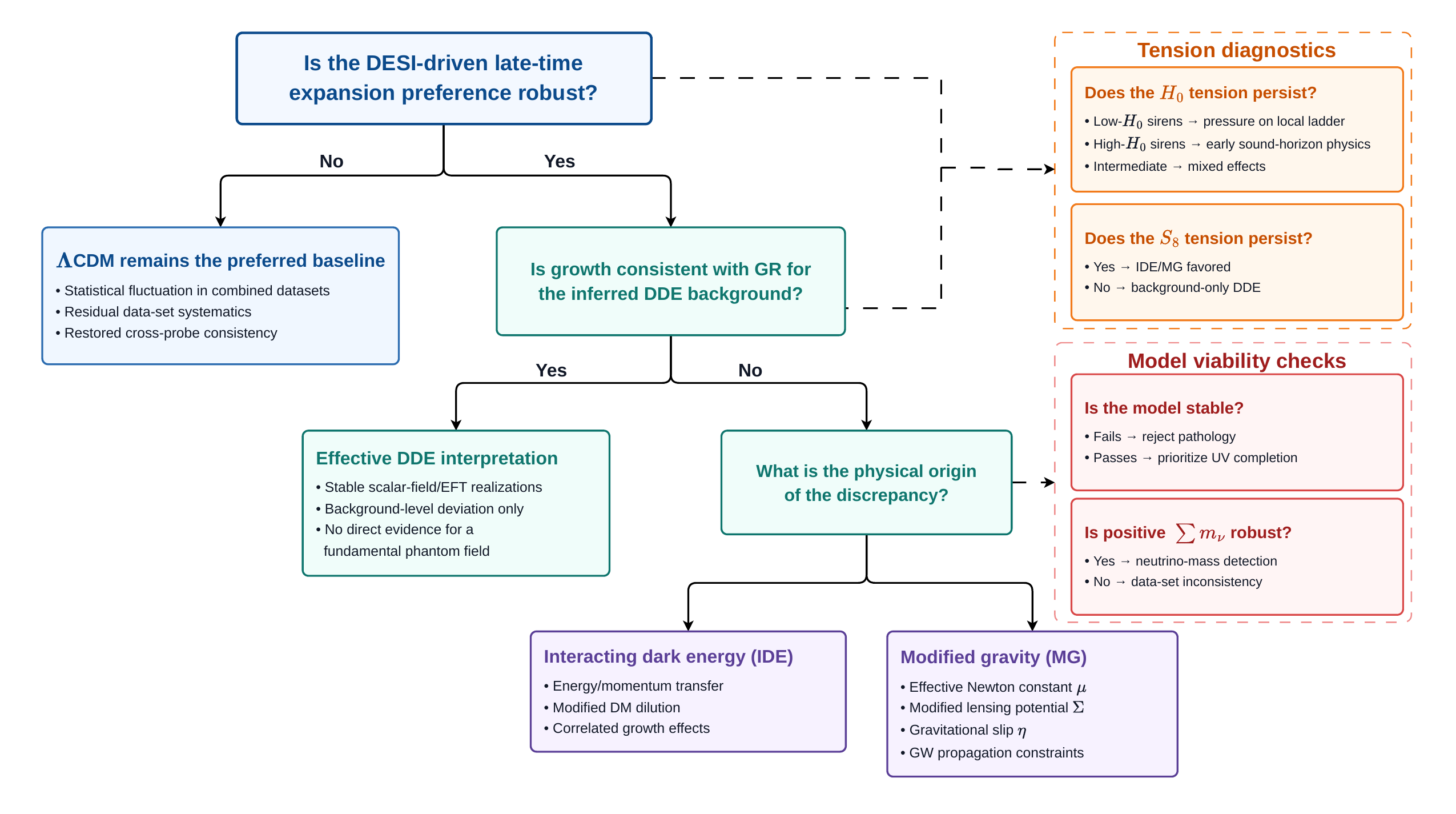}
\caption{
A decision tree for dark-energy physics in the post-DESI era.  The
first question is whether the DESI-driven late-time expansion
preference remains robust with future BAO, supernova and CMB data.  If
the preference weakens, $\Lambda$CDM may remain the preferred baseline,
possibly after improved treatment of statistical fluctuations or
residual data-set systematics.  If the preference persists, growth
observables provide the next diagnostic step.  Consistency with
general relativity for the inferred dynamical-dark-energy background
would favor an effective DDE interpretation, whereas a mismatch between
geometry and growth would point toward interacting dark energy or
modified gravity.  The side panels emphasize that the same framework
must also pass tension diagnostics involving $H_0$ and $S_8$, as well
as model-viability checks such as perturbative stability and robust
neutrino-mass inference.  This schematic summarizes the transition from
post-DESI parameter fitting to physical diagnosis.
}
\label{fig:post_desi_decision_tree}
\end{figure*}

This logic is summarized schematically in
Figure~\ref{fig:post_desi_decision_tree}.  The figure should not be read
as a rigid classification scheme, but as a practical roadmap for
organizing future evidence: the first task is to test the robustness of
the DESI-driven expansion preference, and the next is to determine
whether the same model can pass growth, tension and theoretical
viability checks.

Several points in Figure~\ref{fig:post_desi_decision_tree} are worth
emphasizing.  First, a persistent deviation in the background expansion
does not by itself identify the underlying physics.  The key
discriminator is whether the growth of structure is consistent with
the expansion history predicted by general relativity and an effective
DDE description.  Second, the Hubble and $S_8$ tensions should be used
as consistency diagnostics rather than as independent targets for
parameter adjustment.  Third, any successful interpretation must pass
model-viability checks, including perturbation stability and physically
sensible neutrino-sector inference.  These requirements define the
logic of the next-decade program.

The first branch of the decision tree concerns the robustness of the
DESI-driven preference for dynamical dark energy.  If the full DESI
survey, Euclid, Rubin, Roman, CSST, independent supernova samples and
future BAO measurements continue to prefer the region
$w_0>-1$, $w_a<0$, then the evidence for evolving dark energy will
become substantially more compelling.  Such a result would not by
itself identify the underlying physics, but it would establish that the
cosmological constant is no longer the most adequate effective
description of the late-time expansion history.  In that case, the
main theoretical challenge would be to understand whether the apparent
phantom crossing is fundamental or effective.

If, on the other hand, the preference weakens with future data, the
interpretation will be different but equally informative.  It may mean
that the present signal is driven by statistical fluctuation, residual
systematics, or mild inconsistency among current BAO, CMB and supernova
data sets.  Such an outcome would not diminish the importance of DESI.
It would demonstrate the power of high-precision surveys to stress-test
the standard model and to identify hidden vulnerabilities in data
combination and systematics modeling.  A strengthened $\Lambda$CDM
model after such a test would be a significant scientific result.

The second branch concerns growth of structure.  If future geometry
data continue to prefer a non-$\Lambda$ expansion history, but weak
lensing, redshift-space distortions, CMB lensing and cluster abundances
remain consistent with the growth predicted by general relativity and
minimally coupled dark energy, then a simple effective DDE description
will remain the leading interpretation.  In this case, the task will be
to construct stable scalar-field or effective-field-theory models that
realize the reconstructed $w(z)$ without pathologies.

If, however, the same surveys reveal correlated deviations in growth,
the interpretation will shift.  A mismatch between geometry and growth
would point toward interacting dark-sector physics or modified gravity.
IDE would be favored if the data indicate modified matter dilution,
energy exchange or perturbation behavior in the dark sector while
remaining compatible with general relativity in the visible sector.
Modified gravity would become more compelling if the data reveal
departures in the relation between matter perturbations and metric
potentials, such as anomalous gravitational slip, a modified lensing
potential, or a scale-dependent effective Newton constant.  In this
case, the question of dark energy would become inseparable from tests
of gravity.

A parallel diagnostic concerns the Hubble tension.  If local distance-ladder
measurements remain high while DESI-like DDE continues to prefer a
late-time expansion history that does not raise $H_0$, then simple
late-time dark energy will not be the solution.  The field would then
face three broad possibilities.  First, the local distance ladder may
still contain an unidentified systematic effect.  Second, early-Universe physics may reduce the sound horizon while a separate
late-time effect explains the DESI geometry.  Third, a more complex
dark-sector or gravity model may connect the early and late anomalies.
Standard sirens, time-delay lenses, TRGB distances, Mira variables,
surface-brightness fluctuations and other independent absolute-distance
probes will be decisive in distinguishing these possibilities.

If standard sirens and other late-time absolute-distance probes
converge toward the CMB-calibrated low-$H_0$ value, the pressure will
shift toward local-distance systematics.  If they converge toward the
local distance-ladder value, the early-Universe sound horizon will have
to be modified.  If they give intermediate values, the Hubble tension
may reflect multiple smaller effects rather than a single dramatic
failure of $\Lambda$CDM.  In all cases, DESI has made clear that the
Hubble problem cannot be evaluated independently of the late-time
distance-redshift relation.

A second parallel diagnostic concerns the $S_8$ tension.  A model that explains
DESI but worsens the clustering amplitude is unlikely to provide a
satisfactory global solution.  Conversely, a model that improves the
DESI geometry and naturally lowers the predicted clustering amplitude
would be especially interesting.  IDE and MG models have an advantage
over minimally coupled DDE in this respect because they can affect
growth directly.  But this advantage is also a constraint: the same
mechanism must fit RSD, weak lensing, CMB lensing, galaxy clustering
and cluster abundances across redshift and scale.  Future surveys will
therefore test not only whether $S_8$ is lower than the Planck
$\Lambda$CDM prediction, but whether its redshift and scale dependence
matches a coherent physical model.

Neutrino mass provides an additional consistency test.  If future CMB lensing,
galaxy clustering, weak lensing and 21 cm data produce a robust
positive detection of $\sum m_\nu$ that remains stable under dark-energy extensions, 
cosmology will have achieved a major particle-physics measurement.  If the inferred neutrino mass continues to depend
strongly on the assumed dark-energy model, then $\sum m_\nu$ should be
treated as part of the same dark-sector consistency problem.  A
physically successful model should not require unphysical negative
effective masses or use neutrino parameters merely to absorb
geometrical or growth inconsistencies.

Finally, theoretical viability provides a non-negotiable filter.  A phenomenological
model that fits the data is not necessarily a physical model.  A DDE
model must specify stable perturbations and avoid ghost or gradient
instabilities.  An IDE model must define a covariant energy-momentum
transfer, avoid early-time large-scale instabilities and remain
consistent with structure formation.  A modified-gravity model must
satisfy gravitational-wave speed constraints, screening requirements,
local gravity tests and stability conditions.  The more precise the
data become, the less acceptable it will be to treat $w(z)$, $Q(z)$ or
$\mu(a,k)$ as arbitrary functions without a viable theoretical
completion.

This decision tree also clarifies the role of future facilities.
DESI, Euclid, Rubin, Roman, CSST and other optical surveys will
determine whether the geometrical signal persists.  Weak-lensing and
RSD measurements will test growth.  CMB-S4, Simons Observatory, ACT
and SPT will refine early-Universe calibration, CMB lensing,
$N_{\rm eff}$ and neutrino mass.  Standard sirens from ground- and
space-based gravitational-wave detectors will provide independent
absolute distances.  FRBs will probe baryons and dispersion-distance
relations.  21 cm intensity mapping will measure large-scale structure
with radio systematics and wide redshift coverage.  The decisive
advance will come from their combination, not from any single probe.

In practical terms, the field should move toward several concrete
goals.  First, the evidence for dynamical dark energy should be tested
with independent supernova samples, independent BAO tracers and
independent CMB likelihoods.  Second, DDE, IDE and MG models should be
compared using the same data combinations, priors, perturbation
prescriptions and nonlinear scale cuts whenever possible.  Third,
geometry-only analyses should be complemented by growth-only and
geometry-growth consistency tests.  Fourth, standard sirens, FRBs and
21 cm surveys should be developed not merely as future precision
probes, but as independent arbiters of the current degeneracies.
Fifth, public likelihoods, mock catalogs and reproducible pipelines
should become standard for any claim of dark-energy dynamics.

The current DESI-era observational situation presents a
remarkable combination of opportunity and ambiguity.
On one hand, multiple independent analyses now suggest
that allowing departures from a cosmological constant can
improve the joint description of late-Universe observations.
On the other hand, the statistical significance of these
preferences remains moderate, their interpretation still depends
nontrivially on data selection and parametrization choices, and
multiple physically distinct explanations remain viable.
At present, neither a definitive detection of dynamical dark
energy nor a decisive failure of $\Lambda$CDM can yet be
claimed.

Nevertheless, the implications of the DESI results extend well
beyond the numerical values of $(w_0,w_a)$. A central lesson
emerging from current analyses is that many proposed
extensions beyond $\Lambda$CDM become partially degenerate
at the level of the background expansion history. Dynamical
dark energy, interacting dark sectors, modified gravity,
early-time calibration physics, neutrino effects and residual
observational systematics can all generate qualitatively similar
phenomenological signatures under certain conditions. The key
challenge for future cosmology is therefore not simply to fit an
effective equation of state more precisely, but to determine
whether a globally self-consistent physical interpretation can be
constructed simultaneously across geometry, structure growth,
distance calibration, matter clustering and CMB observables.

This shift is gradually transforming the structure of cosmological
inference itself. Future progress will rely increasingly on
cross-correlations, multi-probe likelihood analyses and internal
consistency tests among different observational sectors.
Geometry probes constrain the expansion history, growth probes
test the perturbation sector, gravitational-wave sirens provide
calibration-independent distances, and emerging observables
such as FRBs and 21-cm surveys probe the baryon distribution
and large-scale matter field in new ways. The long-standing
division between ``precision cosmology'' and ``fundamental
physics'' is therefore becoming increasingly blurred. Precision
itself is no longer sufficient unless different sectors of the
cosmological model remain mutually compatible.

From this perspective, the most important legacy of DESI may
ultimately not be the discovery of a specific dynamical dark
energy model. Instead, DESI may be remembered as the
experiment that transformed dark-energy research from a
parameter-fitting exercise into a broader program of
consistency tests for the standard cosmological framework.
Whether the current anomalies eventually converge toward new
fundamental physics, unresolved systematic effects or more
subtle limitations of existing cosmological modeling, the
post-DESI era has already changed the questions that precision
cosmology is asking about the Universe.


\Acknowledgements{This work was supported by the National Natural Science Foundation of China (Grants Nos. 12533001, 12473001, and 12575049), the National SKA Program of China (Grants Nos. 2022SKA0110200 and 2022SKA0110203), the China Manned Space Program (Grant No. CMS-CSST-2025-A02), and the National 111 Project (Grant No. B16009).}

\InterestConflict{The authors declare that they have no conflict of interest.}





\bibliographystyle{scpma}
\bibliography{dedesi_rev}
\end{multicols}
\end{document}